\documentclass[num-refs]{wiley-article}
\usepackage{microtype}
\usepackage{graphicx}
\usepackage[space]{grffile}
\usepackage{latexsym}
\usepackage{textcomp}
\usepackage{longtable}
\usepackage{tabulary}
\usepackage{booktabs,array,multirow}
\usepackage{amsfonts,amsmath,amssymb}
\usepackage{natbib}
\usepackage{url}
\usepackage{hyperref}
\hypersetup{colorlinks=false,pdfborder={0 0 0}}
\usepackage{etoolbox}

\usepackage{geometry}
\usepackage{setspace}
\usepackage{booktabs}
\usepackage{hyperref}
\usepackage{caption}
\usepackage{enumitem}
\usepackage{tikz}
\usepackage{pgfplots}
\usepackage{tikz}
\usepackage{verbatim}
\usepackage{setspace}
\usetikzlibrary{arrows.meta, positioning, shapes, fit, calc}
\pgfplotsset{compat=1.18} 
\newcommand{\ignore}[1]{}{}

\newif\iflatexml\latexmlfalse

\AtBeginDocument{\DeclareGraphicsExtensions{.pdf,.PDF,.eps,.EPS,.png,.PNG,.tif,.TIF,.jpg,.JPG,.jpeg,.JPEG}}

\usepackage[utf8]{inputenc}
\usepackage[english]{babel}

\usepackage{siunitx}

\iflatexml

\else

\paperfield{Time Series Analysis}
\corraddress{Qiang Zheng, Microsoft Corporation, Redmond, WA, USA}
\corremail{qiangzheng@microsoft.com}
\presentadd{Microsoft Corporation, Redmond, WA, USA}
\fundinginfo{None}
\fi

\papertype{Original Article}

\title{Stochastic Volatility Models with Long Memory: A Comprehensive Review of Theory, Inference and Applications}

\author[1]{Qiang Zheng}
\author[2]{Shelton Peiris}
\author[3]{Jennifer S.K. Chan}
\author[4]{Zhenglyu Huang}
\affil[1]{Microsoft Corporation, Redmond, WA, USA}
\affil[2,3,4]{School of Mathematics \& Statistics, The University of Sydney, Australia}

\runningauthor{Qiang Zheng, Shelton Peiris, Jennifer S.K. Chan and Zhenglyu Huang}

\begin{document}

\maketitle
\selectlanguage{english}
\begin{abstract}
Stochastic volatility models play a central role in modelling time-varying volatility in financial and economic time series. This review provides a concise overview of the development of SV models, from standard formulations to modern extensions incorporating heavy tails, leverage effects, long memory, realized volatility, and Gegenbauer cyclical dependence structures. Particular attention is given to Long Memory Stochastic Volatility and Gegenbauer stochastic volatility models that capture persistent and cyclical volatility dynamics commonly observed in financial markets. The paper surveys major estimation and inference approaches, including likelihood-based, Bayesian, simulation-based, and spectral-domain methods.
We also review key empirical applications in risk management, asset pricing, and financial forecasting, and discuss ongoing challenges such as distinguishing long memory from structural breaks and balancing model interpretability with predictive accuracy. The review highlights both classical foundations and emerging directions in stochastic volatility modelling.

\end{abstract}%

\section{Introduction} Modelling and forecasting volatility remain central problems in financial econometrics, quantitative finance, and applied time series analysis. Volatility plays a fundamental role in derivative pricing, portfolio allocation, risk management, Value-at-Risk estimation, option pricing, and macroeconomic policy analysis. Financial return series are well known to exhibit several important stylized features, including volatility clustering, heavy tails, asymmetry, leverage effects, persistence, and alternating periods of tranquil and turbulent market behaviour. These empirical characteristics have motivated the development of increasingly sophisticated statistical models capable of capturing complex dynamic dependence structures in financial volatility. 

Among the most influential approaches are stochastic volatility (SV) models, which treat volatility as an unobserved latent stochastic process evolving dynamically over time. The pioneering contribution of \cite{taylor1986modelling} introduced a parsimonious SV specification in which logarithmic volatility follows a latent autoregressive process. Compared with deterministic conditional variance models such as ARCH and GARCH, SV models provide a flexible probabilistic framework that naturally accommodates nonlinear dynamics and latent random variation. A key distinction between SV and GARCH models is that, in SV models, volatility evolves independently of past observed returns, making them more consistent with continuous-time diffusion models such as those used in option pricing (e.g., \cite{heston1993closed}). Since their introduction, SV models have become a major component of modern financial econometrics and have been extended in numerous directions, including heavy-tailed distributions, jumps, leverage effects, realised volatility structures, multivariate dependence models, and high-frequency formulations. 

Although the standard SV model captures short-run persistence effectively, extensive empirical evidence suggests that financial volatility often exhibits substantially stronger persistence than can be generated by simple short-memory autoregressive dynamics. Empirical evidence has consistently demonstrated the presence of long memory in financial time series across a wide range of markets and asset classes, including stock indices, commodities, and exchange rates. 
An important empirical finding of \cite{ding1993long} is that, although asset returns themselves typically exhibit little or no serial correlation—consistent with weak-form market efficiency—nonlinear transformations of returns display strong and persistent dependence. In particular, squared returns, absolute returns $|y_t|$, and more generally power transformations $|y_t|^{\alpha}$ exhibit autocorrelations that decay very slowly. This persistence in volatility proxies suggests that the underlying volatility process is governed by long-memory dynamics \cite{so2000long}. Failure of short-memory models to account for such behaviour can lead to underestimation of long-term risk and reduced accuracy in volatility forecasting \citep{deo2006forecasting,chronopoulou2012longmemorySV}.

To capture such features, \cite{ding1993long} proposed the Asymmetric Power ARCH (A-PARCH) model, which accommodates flexible power transformations and asymmetry. However, despite its ability to model important stylised features, the implied autocorrelation structure of volatility in A-PARCH still decays exponentially, and therefore does not fully capture true long-range dependence.
A key stylised fact, emphasised by \cite{ding1993long}, is that the autocorrelation function (ACF) of squared, absolute returns or  and realized volatility measures decays at a slow, hyperbolic rate rather than at an exponential rate. This behaviour, referred to as \emph{long memory} or \emph{long-range dependence}, implies that dependence between volatility observations persists even over long lags. It has been documented across equity markets, exchange rates, commodity prices, interest rates, and cryptocurrency returns. 
Subsequent econometric developments, including \cite{baillie1996long,breidt1998detection}, formalised this phenomenon within the framework of fractionally integrated processes. Early discussions of long memory also arose in spatial statistics \cite{whittle1956variation} and in the analysis of precise physical measurements exhibiting hyperbolic decay \cite{beran1992goodness}. 

The presence of long memory implies that volatility shocks may continue to influence future volatility over long horizons, even when the corresponding return series themselves display little or no serial correlation. The existence of long-range dependence in volatility motivated the development of Long-Memory Stochastic Volatility (LMSV) models, in which the latent volatility process follows a fractionally integrated structure was independently proposed by \citep{harveyl2002long,breidt1998detection}. Such models extend the standard SV framework by allowing persistent dependence to decay slowly over time while maintaining stationarity under suitable parameter restrictions. 
The influential work of \cite{breidt1998long} established a formal framework for LMSV models and demonstrated that fractional dynamics can reproduce the slowly decaying dependence structures observed empirically in financial volatility data. Since then, a substantial literature has emerged examining the theoretical properties, statistical inference procedures, forecasting performance, and empirical applications of LMSV
models. 

In addition, empirical evidence also suggests that many real-world series possess long-range dependence around non-zero frequencies. Examples include business cycles in macroeconomics, seasonal climate oscillations, electricity demand patterns, internet traffic, and periodic volatility dynamics in financial markets. These financial and economic volatility series display cyclical or seasonal persistence associated with trading patterns, business cycles, intraday periodicities, and market microstructure effects. In such situations, the ACF displays oscillatory behaviour with slow hyperbolic decay, indicating cyclical long memory rather than standard persistence.
An important extension of literature concerns this generalized and cyclical long-memory structures. Standard fractional integration models generate persistence concentrated at the zero frequency and are therefore primarily suited only to monotonic long-range dependence. 

To accommodate the oscillatory ACF behaviour, generalised fractional models based on Gegenbauer processes allow spectral poles to occur at nonzero frequencies, thereby capturing cyclical long-memory behaviour. Foundational {\em theoretical developments} on Gegenbauer and cyclical long-memory processes were established by \cite{gray1989onthestationary}, \cite{chung1996generalized}, and \cite{giraitis2001long}. Building on these developments, several authors have extended Gegenbauer structures to SV and related financial models. 
Furthermore, in many empirical applications, volatility persistence is not concentrated at a single frequency. Instead, multiple dominant cyclical components may coexist, reflecting seasonal, business-cycle, intraday, weekly, monthly, or other periodic effects. Standard or single-factor GSV models are often inadequate for capturing these complex multi-scale dependence structures. To address this limitation, more general $K$-factor GSV models have subsequently been developed, allowing multiple latent volatility factors operating at different frequencies.

Literature including \cite{breidt1998detection}, \cite{harvey1998long}, 
\cite{asai2006multivariate}, \cite{asai2016revisited}, and 
\cite{peiris2017generalized} examined LMSV 
structures and their {\em applications} to financial time series modelling and 
forecasting. In particular, \cite{peiris2017generalized} developed generalized 
fractional LMSV models that extend standard SV 
specifications by allowing more flexible persistence dynamics in latent 
volatility processes. Related work by \cite{asai2016revisited} investigated 
generalized fractional processes with long memory and time-dependent volatility 
behaviour. In parallel, cyclical long-memory and Gegenbauer-type processes, 
which permit spectral poles at non-zero frequencies, were developed by 
\cite{gray1989onthestationary} and \cite{woodward1998estimation}. Collectively, 
these studies demonstrate that generalized and Gegenbauer-type SV (GSV) models provide flexible frameworks for capturing both persistent and 
cyclical dependence structures commonly observed in empirical financial volatility series, particularly in realized volatility and high-frequency financial applications. Consequently, GSV models have become increasingly important in the analysis of cyclical persistent time series, especially in applications involving seasonal or periodic long-memory behaviour. 

The increasing availability of high-frequency financial data has led to substantial interest in realized-volatility-based SV models. Unlike traditional SV models that rely solely on daily returns, realized volatility measures exploit intraday information and therefore provide more accurate and informative proxies for the latent volatility process. Numerous empirical studies have documented that realized volatility series exhibit pronounced volatility clustering, strong persistence, long-range dependence, and 
cyclical patterns associated with trading-day effects, weekly seasonality, market microstructure effects, and other recurrent economic phenomena. These empirical characteristics motivate the development of realised volatility model such as Realised GSV (RGSV) models. 

Another well-known empirical phenomenon is the  \emph{leverage effect}, whereby negative returns are associated with subsequent increases in volatility \citep{black1976},
implying a negative correlation between return shocks and subsequent volatility innovations \citep{harvey1996estimation}. The  Leverage GSV (LGSV) model combines long-range dependence, cyclical persistence, volatility clustering, heavy tails and asymmetric volatility responses within a unified framework. As such, it provides a flexible and empirically relevant extension of conventional SV models for financial and economic applications.

While these extensions focus on capturing diverse persistence pattern in volatility, many observed time series in economics, climatology, hydrology, and environmental sciences exhibit 
long range and cyclical/seasonal persistent dependence in the observation rather than volatility series. Classical short-memory ARMA models are often inadequate for capturing such slowly decaying dependence structures in the ACF of  observations. Although ARFIMA models successfully incorporate long memory through fractional differencing, they assume that the persistence is concentrated at the zero frequency. The Gegenbauer ARMA (GARMA) models \citep{gray1989onthestationary} were proposed to capture the persistence of the observations with spectral peaks that move away from the zero frequency. The GARMA model can be further extended to incorporate SV modelling.  

At the same time, advances in computational statistics have substantially expanded the scope and practical implementation of SV models. Because volatility is latent and the resulting likelihood functions are analytically intractable in many cases, estimation of SV models has historically been computationally challenging. Consequently, a wide range of inferential methods has been developed, including quasi-maximum likelihood estimation, generalized method of moments, Bayesian Markov chain Monte Carlo methods, particle filtering, 
simulation-based likelihood estimation, Kalman filtering approximations, Whittle likelihood procedures, spectral-domain methods, and semiparametric approaches. Bayesian methods in particular have become highly influential due to their flexibility in handling latent processes, parameter uncertainty, nonlinearities, and high-dimensional model structures. 

Deep learning architectures such as recurrent neural networks, long short-term memory  networks, gated recurrent unit, transformers, and hybrid econometric-learning frameworks have been increasingly applied to volatility forecasting and risk prediction problems. Although such methods often demonstrate strong predictive performance, they also raise important issues regarding interpretability, overfitting, computational complexity, and theoretical justification. Consequently, understanding the relative strengths and limitations of classical SV models and modern machine learning approaches has become an important area of current research. 

In addition to methodological developments, SV models have found extensive applications in finance, economics, energy markets, environmental studies, and macroeconomic volatility analysis. They are widely used in option pricing, asset allocation, portfolio optimization, systemic risk measurement, volatility forecasting, and stress testing. The availability of high-frequency financial data and realized volatility measures has further stimulated research into more flexible SV specifications capable of capturing intraday dynamics, jumps, periodic behaviour, and multiple persistence structures simultaneously. Despite substantial progress, several important challenges remain open in the SV literature. 

One major issue concerns the distinction between genuine long memory and structural breaks, since structural changes in volatility regimes may produce persistence patterns that resemble fractional dependence. Other challenges involve the estimation of highly persistent latent processes, scalability for high-dimensional multivariate systems, robustness to model misspecification, and balancing predictive accuracy with interpretability. Moreover, the increasing integration of machine learning techniques with classical econometric models raises new theoretical and practical questions regarding model validation, explainability, and statistical inference. The objective of this review is to provide a comprehensive overview of SV models with long memory, with particular emphasis on generalized and cyclical long-memory formulations. 

In summary, this paper surveys the evolution of SV modelling from the standard latent volatility framework to modern extensions incorporating leverage effects, heavy tails, realized volatility, fractional dependence, and Gegenbauer cyclical structures. The review also examines generalized ARMA (GARMA) SV model in which observations, instead of volatilities, adopt Gegenbauer cyclical structures. The major inferential methodologies for these models, including likelihood-based, Bayesian, spectral-domain, semiparametric, and simulation-based estimation approaches, are also comprehensively reviewed. 
In addition, we demonstrate empirical applications, evaluate model performance, 
and discuss unresolved issues that continue to motivate ongoing research in this rapidly evolving field. 

The remainder of the paper is organized as follows. Section~\ref{ch:2} reviews the classical stochastic volatility framework and its major extensions. Section~\ref{ch:3} reviews long-memory concept as the theoretical foundations. Section~\ref{ch:4} defines the LMSV models. Section~\ref{ch:5} examines generalized and Gegenbauer stochastic volatility models with cyclical dependence structures. Section~\ref{ch:6} surveys estimation and inference methodologies for stochastic volatility models. Section~\ref{ch:7} Considers a numerical study and reviews empirical applications. Finally, Section~\ref{ch:8} concludes with directions for future research. Appendices with program codes are provided in available the GitHub repository at \url{https://github.com/qiang-group/SV_Models}. 

\section{Stochastic Volatility Models} \label{ch:2}

\subsection{Standard Stochastic Volatility Framework}

SV models constitute a fundamental class of models in financial econometrics, in which volatility is treated as an unobserved latent stochastic process rather than a deterministic function of past returns. This framework provides greater flexibility than ARCH/GARCH-type models in capturing persistent, irregular, and time-varying volatility dynamics.

The canonical SV model, originally proposed by \cite{taylor1986modelling}, is formulated in a state-space representation consisting of an observation equation and a latent state equation:
\begin{align}
    y_t &= \exp\left(\frac{h_t}{2}\right)\varepsilon_t, \qquad \varepsilon_t \stackrel{i.i.d}{\sim} N(0,1), \label{eq:sv_obs} \\
    h_t &= \mu + \phi (h_{t-1} - \mu) + \eta_t, \quad |\phi| < 1, \quad \eta_t \stackrel{i.i.d}{\sim} N(0,\sigma_\eta^2), \label{eq:sv_state}
\end{align}
where 
$y_t$ denotes the mean-corrected asset return at time $t$,
$y_t \mid h_t \stackrel{i.i.d}{\sim} N\left(0, \sigma_t^2\right)$,  
$h_t = \log(\sigma_t^2)$ is the latent log-volatility,
$\mu$ is the long-run mean of $h_t$,
$\phi$ ($|\phi|<1$) governs the persistence of volatility,
$\sigma_\eta^2$ represents the variance of volatility innovations, 
and 
the innovation processes $\{\varepsilon_t\}$ and $\{\eta_t\}$ are typically assumed to be independent. 

Although the unconditional distribution of $y_t$ is a scale mixture of normals, which naturally generates leptokurtosis (fat tails), a well-documented stylized fact in financial returns.
The autoregressive structure of $h_t$ allows the model to capture volatility clustering. In particular, when $\phi$ is close to unity, shocks to volatility decay slowly, producing long periods of high or low volatility. The parameter $\sigma_\eta^2$ is often referred to as the \emph{volatility of volatility}, controlling the magnitude of fluctuations in the latent process.

\subsection{Stochastic Volatility with Leverage Effect}


To incorporate leverage effect, the simplest form can be written by allowing dependence between $\varepsilon_t$ and $\eta_t$ in Eq.~\eqref{eq:sv_obs} and \eqref{eq:sv_state} by writing the volatility dynamics 
as a bivariate normal structure:
\begin{equation}
\begin{pmatrix}
\varepsilon_t \\
\eta_{t}
\end{pmatrix}
\stackrel{i.i.d}{\sim} N \left(
\begin{pmatrix}
0 \\
0
\end{pmatrix},
\begin{pmatrix}
1 & \rho \sigma_\eta \\
\rho \sigma_\eta & \sigma_\eta^2
\end{pmatrix}
\right),
\label{eq:leverage_model}
\end{equation}
where $\rho = \mathrm{Corr}(\varepsilon_t,\eta_{t})$ captures the leverage effect. 
For most equity return series, empirical evidence suggests that $\rho<0$. In this case, a large negative return shock ($\varepsilon_t<0$) tends to be associated with a positive innovation in volatility, leading to higher future volatility. 
Consequently, bad news increases future volatility more than good news, which is the essence of the leverage effect. This phenomenon applies to all subsequent leverage models.

An alternative representation to capture the dependency in \eqref{eq:leverage_model} is given by
\begin{equation}
\eta_t
=
\rho\sigma_\eta \varepsilon_t
+
\sigma_\eta\sqrt{1-\rho^2}\,\varepsilon_t',
\label{eq:gsv_leverage_representation}
\end{equation}
where \(\varepsilon_t'\stackrel{i.i.d}{\sim} N(0,1)\) and \(\varepsilon_t'\) is independent of \(\varepsilon_t\). This decomposition provides an equivalent formulation of the leverage effect by explicitly incorporating the correlation between the return and volatility innovations.

Statistical inference concerning the leverage effect may be conducted through tests of
\[
H_0:\rho=0
\qquad \text{against} \qquad
H_1:\rho<0,
\]
thereby providing a direct assessment of the empirical importance of leverage in a given financial time series.

The inclusion of leverage effects has several important implications. First, it induces asymmetry in the joint distribution of returns and volatility, even when the marginal distribution of $\varepsilon_t$ is symmetric. Second, it allows volatility to respond differently to positive and negative return shocks while retaining the long-memory and cyclical persistence generated by the Gegenbauer operators. Third, the leverage specification improves the ability of the model to capture important features of financial data, including volatility forecasting performance, option valuation dynamics, and risk management measures.
The SVL model provides a flexible and realistic framework 
for applications in financial risk management, derivative pricing, and volatility forecasting.
An important extension of the classical SV framework involves incorporating \emph{long memory} into the volatility dynamics, leading to LMSV models as discussed in the next sectioin. 

\section{Long Memory Concept} \label{ch:3}
This section reviews two important concepts of long memory, the standard fractional differencing process and the Gegenbauer process.

\subsection{Standard Long Memory process}
Long memory in a time series is typically characterised by a stationary process whose autocovariance function decays slowly at a hyperbolic, or power-law, rate,
\[
\gamma_j \sim C j^{2d-1}, \qquad d \in (0, 0.5)
\]
as \(j\to\infty\), where \(C\neq 0\); see, for example, \cite{baillie1996long,bhattacharya2012long,shi2025fractional}. This contrasts with the exponential decay commonly observed in short-memory ARMA processes. Consequently, the ACF
\(
\rho_Y(j)=\frac{\gamma_j}{\gamma_0}
\)
is not absolutely summable, and hence
\(
\sum_{j=-\infty}^{\infty} |\rho_Y(j)|=\infty,
\)
which is a key defining feature of long-range dependence \citep{teyssiere2006long}. 
This concept was formalised through the introduction of fractional differencing, commonly denoted by $I(d)$, and the autoregressive fractionally integrated moving average (ARFIMA) class of processes \cite{granger1980introduction,hosking1981fractional,baillie1996long}. 

Let $B$ be the backshift operator. Then, formally, long memory can be represented using the fractional differencing operator $(1-B)^d$ applied to a process $\{x_t\}$, defined via the binomial expansion
\[
(1-B)^d = \sum_{j=0}^{\infty} \frac{\Gamma(d+1)}{\Gamma(d-j+1)\Gamma(j+1)} (-B)^j.
\]
It can be shown that the autocorrelations are summable only when \(d<0\), whereas they diverge for \(d \ge 0\). In particular, when \(d \in (0,0.5)\), the process remains stationary but exhibits long-memory behaviour, with autocorrelations decaying at a hyperbolic rate rather than the exponential decay characteristic of short-memory ARMA processes. Since \((1-B)^d x_t\) is stationary for \(d \in (0,0.5)\), the process \(\{x_t\}\) is said to be integrated of order \(d\), denoted by \(I(d)\). However, when \(d \ge 0.5\), the process becomes non-stationary.

To model a general stationary long-memory time series, the  ARFIMA\((p,d,q)\) model is defined as follows:
\begin{equation}
\Phi(B)(1-B)^d x_t = \Theta(B) \epsilon_t, \qquad \epsilon_t \stackrel{i.i.d}{\sim} N(0,\sigma^2), \ d \in (0, 0.5)
\label{eq:arfima}
\end{equation}
where \(\Phi(B) = 1 - \phi_1 B - \cdots - \phi_p B^p, 
\
\Theta(B) = 1 + \theta_1 B + \cdots + \theta_q B^q\)
denote the stationary autoregressive (AR) and invertible moving average (MA) polynomials of orders $p$ and $q$, respectively. 
This class of models provides a flexible framework for capturing both short-run dynamics through the ARMA components and long-range dependence through the fractional differencing parameter $d$. 
This persistence is now recognised as a fundamental stylised fact that volatility models must adequately capture.

\subsection{Gegenbauer Process}

A Gegenbauer long-memory time series $x_t$ is a stationary stochastic process generated through fractional powers of the Gegenbauer operator given by 
\begin{equation}
\Phi(B)(1-2uB+B^2)^d x_t = \Theta(B) \epsilon_t, \qquad u=\cos(\omega), \label{eq:Gegen Process}
\end{equation}
where $\Phi(B), \Theta(B)$ and $\epsilon_t$ are as defined in Eq.~\eqref{eq:arfima}. The parameter $d$ determines the strength of long memory. For suitable values of $d$, the ACF decays slowly at a hyperbolic rate while exhibiting cyclical oscillations. The parameter $u=\cos(\omega)$ specifies the frequency at which the spectral density has a pole. An important special case occurs when $u=1$, since
\[
1-2B+B^2=(1-B)^2,
\]
and the Gegenbauer process reduces to the standard fractional process associated with ARFIMA models. 

The Gegenbauer process can be written as 
\begin{equation}
 (1-2u_kB+B^2)^{-d_k}
=
\sum_{j=0}^{\infty}\lambda_{j,k} B^j, \qquad   \lambda_{j,k}
=
\sum_{i=0}^{\lfloor j/2 \rfloor}
(-1)^i
\frac{\Gamma(d_k+j-i)}
{\Gamma(d_k)\,i!\,(j-2i)!}
(2u_k)^{j-2i},
\qquad j=0,1,2,\ldots
\label{eq:GegenCoeff}
\end{equation}
where the coefficients $\lambda_{j,k}$ are known as the Gegenbauer polynomial of degree \(j\)
with parameter $u_k$ and $d_k\in (0, 0.5)$. In case of 1-factor Gegenbauer, we can drop the subscript $k$.

Substantial literature demonstrated that standard SV models tend to underestimate the degree of persistence observed in financial volatility.
To address these limitations, the next section reviews the class of LMSV models, which explicitly incorporate fractional dynamics to better capture the persistence observed in empirical volatility series.

\section{Long-Memory Stochastic Volatility Models} \label{ch:4}
This section starts with the general LMSV model, where latent volatility follows a fractionally integrated ARFIMA type process. Next, it explores important extensions, such as the leverage effect.

\subsection{Standard Long-Memory Stochastic Volatility Models}

The model structure of LMSV model includes the observation model in Eq.~\eqref{eq:sv_obs} but replaces the AR(1) specification of $h_t$ in Eq.~\eqref{eq:sv_state} by a fractionally integrated process
\begin{equation}
\Phi(B)(1-B)^d (h_t - \mu) = \Theta(B) \eta_t,\quad d \in (0,0.5), \label{eq:lmsv_vol}
\end{equation}
where $d$ controls the degree of persistence, and $\omega$ determines the dominant cyclical frequency. For $d \in (0,0.5)$, the fractional differencing operator is defined via the generalised binomial expansion, the corresponding infinite MA representation when $\Phi(B) = \Theta(B) = 1$ is 
$$ h_t = \mu + \sum_{j=0}^{\infty} \psi_j \eta_{t-j},
\ \mbox{where} \quad \psi_j = \frac{\Gamma(j+d)}{\Gamma(j+1)\Gamma(d)}. $$
When $d=0$, the model reduces to the classical SV model.
The corresponding spectral density function (sdf) of $h_t$ behaves as
\(
f_h(\omega) \propto |\omega|^{-2d},
\ \omega \to 0,
\)
implying strong low-frequency persistence.

\subsection{Long-Memory Stochastic Volatility  with Leverage}

To incorporate leverage effects, the LMSV Leverage (LMSVL) model is extended similar to SVL by including   
the leverage model in Eq.~\eqref{eq:leverage_model} with 
$\text{Corr}(\varepsilon_t, \eta_{t}) = \rho$. 
Taking logarithms of squared returns in Eq.~\eqref{eq:sv_obs}, the model can be written as
\begin{equation}
\log y_t^2 = h_t + \log \varepsilon_t^2, \label{eq:log y2 basic}
\end{equation}
and we obtain
\begin{equation}
\text{Cov}(\log y_t^2, \, \log y_{t-j}^2)
=
\text{Cov}(h_t, \, h_{t-j}),
\end{equation}
since $\log \varepsilon_t^2$ is independent across time.
Thus the long-memory property of $h_t$ is inherited by
$\log y_t^2$.

\subsection{Standard  Gegenbauer Stochastic Volatility Models} \label{sec:LMSV models}

To capture the cyclical long memory aware from business cycles and seasonality in some demand patterns, GSV model extends the fractional differencing framework in LMSV model by introducing singularities at non-zero frequencies using  
the Gegenbauer operator in Eq.~\eqref{eq:Gegen Process}.
A standard GSV model 
is defined as
\begin{eqnarray}
 y_t &=& \exp\!\left(\tfrac{h_t}{2}\right)\varepsilon_t, 
    \quad \varepsilon_t \stackrel{i.i.d}{\sim} N(0,1), \label{eq:gsvMean}\\
\Phi(B) \left(1 - 2u B + B^2\right)^{d}(h_t-\mu)
&=& \Theta(B)\,\eta_t, \quad \eta_t \stackrel{i.i.d}{\sim} N(0,\sigma_\eta^2),
\label{eq:gsvVar} 
\end{eqnarray}
where the
parameters $u$ is a real number satisfying $|u|\leq 1$, and  the constant $\mu$ is the mean of the stationary process.
The resulting GSV models provide a flexible framework capable of simultaneously capturing 
long-range dependence,
cyclical persistence,
oscillatory autocorrelation structures, and
spectral peaks away from the zero frequency.


\subsection{K-factor Gegenbauer Stochastic Volatility Models}


To accommodate multiple sources of cyclical persistence, we consider a general $K$-factor GSV model
allowing the latent volatility process to exhibit long-range dependence around several distinct frequencies simultaneously. 
The observed process is defined by Eq.~\eqref{eq:sv_obs}
and the latent log-volatility process satisfies
\begin{equation}
\prod_{k=1}^{K}
\left(1-2u_kB+B^2\right)^{d_k}
h_t
=
\eta_t,
\qquad
\eta_t \stackrel{i.i.d}{\sim} N(0,\sigma_\eta^2),
\label{eq:KGSV_latent}
\end{equation}
with 
$
u_k=\cos(\omega_k),
\ 
0<\omega_k<\pi,
\
k=1,\ldots,K. $
Here, the parameter $d_k$ controls the degree of long-range dependence associated with the frequency $\omega_k$, while the Gegenbauer factor
$\left(1-2u_kB+B^2\right)^{d_k}$
generates a spectral pole at $\omega_k$. Consequently, the model can capture persistent cyclical behaviour at multiple frequencies simultaneously.

Assuming stationarity, the latent volatility process admits the infinite moving-average representation
\begin{equation}
h_t
=
\sum_{j=0}^{\infty}
\psi_j \eta_{t-j},
\label{eq:KGSV_MA}
\end{equation}
where the coefficients $\psi_j$ are determined by the Gegenbauer expansion
\begin{equation}
\prod_{k=1}^{K}
\left(1-2u_kB+B^2\right)^{-d_k}
=
\sum_{j=0}^{\infty}
\psi_j B^j, \qquad \psi_j = \sum_{k \in I_j}  \lambda_{j_k, k} \label{eq:KGSV_expansion}
\end{equation}
where the index set $I_j=\{(1,\dots,k):j_1+\cdots + j_k = j \}$ and $\lambda_{j,k}$ is defined in Eq.~\eqref{eq:GegenCoeff}. The spectral density of $h_t$ is 
\begin{equation}
f_{h}(\omega)
=
\frac{\sigma_\eta^2}{2\pi}
\prod_{k=1}^{K}
\left[
2(\cos \omega- \cos\omega_k)
\right]^{-2d_k},
\qquad
-\pi<\omega < \pi.
\label{eq:KGSV_spectrum}
\end{equation}
The spectral density exhibits poles at the frequencies $\omega_k, k = 1,\dots K$, generating hyperbolically decaying autocorrelations combined with cyclical oscillations. 

Several important special cases arise naturally. When $K=1$, the model reduces to the single-factor GSV model. When $u_k=1$ for all $k$, the model becomes a multifactor LMSV model. When $d_k=0$ for all $k$, the specification reduces to a conventional SV model with short-memory dynamics.

\subsection{Realized Gegenbauer Stochastic Volatility Models}

Realised volatility measure  $RV_t$  observed at time $t$ can be constructed as
\[
RV_t=\sum_{j=1}^{M} y_{t,j}^{\,2},
\]
where $y_{t,j}$ denotes the $j$th intraday return during period $t$, and $M$ is the number of intraday sampling intervals. More sophisticated measures, including realized kernels, bipower variation, and jump-robust estimators, may also be incorporated within the same framework. Incorporating realised volatilities, 
a general $K$-factor Realised GSV (RGSV) model is defined by the observation model in Eq.~\eqref{eq:sv_obs} together with
\begin{align}
\log(RV_t)
&=
\mu+h_t+\xi_t,
\label{eq:rgsv_measurement}
\\
h_t
&=\prod_{k=1}^{K}
\left(1-2u_kB+B^2\right)^{-d_k}
\eta_t,
\qquad
\eta_t \stackrel{i.i.d}{\sim} N(0,\sigma_\eta^2),
\label{eq:rgsv_state}
\end{align}
where $\mu$ denotes the unconditional mean level of log-volatility, and $\xi_t$ is a measurement-error process.
The parameters
\(u_k=\cos(\omega_k),
\
k=1,\ldots,K,\)
determine the cyclical frequencies $\omega_k$, while the corresponding Gegenbauer parameters $d_k$ govern the degree of persistence around these frequencies.
Consequently, the latent volatility process may exhibit long-memory behaviour concentrated around one or more cyclical frequencies, thereby capturing oscillatory persistence structures commonly observed in realized volatility series.

Compared with high-order ARMA specifications, HAR-RV models, and conventional LMSV models, the RGSV framework provides a parsimonious representation of persistent volatility dynamics while retaining the ability to model multiple cyclical long-memory components. This flexibility is particularly valuable in financial markets where volatility persistence is distributed across several temporal scales.
Overall, the RGSV framework provides a flexible and theoretically coherent approach for modelling realized volatility dynamics in financial and economic time series exhibiting both long memory and cyclical persistence.

\subsection{Leverage Effects in Gegenbauer Stochastic Volatility Models}

Within the $K$-factor GSV framework, the leverage effect is similarly  incorporated by allowing contemporaneous dependence between the return innovation and the volatility innovation. Specifically, consider the model with observation model in Eq.~\eqref{eq:sv_obs} and
\begin{align}
h_t-\mu
&=\prod_{k=1}^{K}
\left(1-2u_kB+B^2\right)^{-d_k}
\eta_t,
\label{eq:gsv_leverage_state}
\end{align}
where $\mu$ denotes the unconditional mean of the latent log-volatility process and the innovation vector
$(\varepsilon_t,\eta_t)^\top$ satisfies
\(
E(\varepsilon_t)=0,
\
E(\eta_t)=0, \
\mathrm{Var}(\varepsilon_t)=1,
\
\mathrm{Var}(\eta_t)=\sigma_\eta^2,
\)
with
\(
\mathrm{Cov}(\varepsilon_t,\eta_t)
=
\rho\sigma_\eta,
\ |\rho|<1.
\)
An equivalent representation is obtained by Eq.~\eqref{eq:gsv_leverage_representation}. This formulation explicitly introduces correlation between the return and volatility innovations while preserving the Gegenbauer long-memory structure of the latent volatility process.

The leverage extension can also be incorporated naturally within the RGSV framework discussed in the previous section. In that setting, the correlation between return and volatility innovations influences both the latent volatility dynamics and the behaviour of realized volatility measures, thereby providing a richer description of the interaction between returns and observed volatility proxies.

Estimation of the leverage parameter $\rho$ may be undertaken jointly with the persistence parameters $\{d_k\}$, the frequency parameters $\{\omega_k\}$, and the volatility innovation variance $\sigma_\eta^2$ using likelihood-based, Bayesian, particle-filtering, or frequency-domain estimation methods.


\subsection{Multivariate Gegenbauer Stochastic Volatility Models}

In many financial and economic applications, interest centres on the joint dynamics of returns and volatilities across multiple assets, sectors, markets, or geographical regions. Such settings require models that simultaneously capture cross-sectional dependence, volatility spillovers, common persistence patterns, and cyclical long-memory behaviour. To accommodate these features, the univariate GSV framework may be extended naturally to a multivariate setting.

Let
\(
\mathbf{y}_t=(y_{1t},y_{2t},\ldots,y_{mt})'
\)
denote an $m$-dimensional vector of asset returns, and let
\(
\mathbf{h}_t=(h_{1t},h_{2t},\ldots,h_{mt})'
\)
represent the corresponding vector of latent log-volatility processes. A general multivariate GSV (MGSV) model may be written as
\begin{align}
\mathbf{y}_t
&=
\exp\!\left(\frac{\mathbf{h}_t}{2}\right)
\odot
\boldsymbol{\varepsilon}_t,
\label{eq:mgsv_obs}
\\
\mathbf{G}(B)
\bigl(\mathbf{h}_t-\boldsymbol{\mu}\bigr)
&=
\boldsymbol{\eta}_t,
\label{eq:mgsv_state}
\end{align}
where $\odot$ denotes element-wise multiplication, $\boldsymbol{\mu}$ is the vector of unconditional mean log-volatilities, and $\mathbf{G}(B)$ is a matrix-valued Gegenbauer operator. In its simplest form, $\mathbf{G}(B)$ may be specified as a diagonal matrix,
\begin{eqnarray*}
\mathbf{G}(B)
& = & 
\mathrm{diag}
\left\{
G_1(B),\ldots,G_m(B)
\right\}, \\
\mbox{where} \hspace{30mm} G_i(B)
& = &
\prod_{k=1}^{K_i}
\left(1-2u_{ik}B+B^2\right)^{d_{ik}},
\qquad
u_{ik}=\cos(\omega_{ik}), \hspace{50mm}
\end{eqnarray*}
although more general block-diagonal or fully parameterized structures may also be considered.
The innovation vectors
\[
\boldsymbol{\varepsilon}_t
\stackrel{i.i.d}{\sim}
N(\bm{0},\mathbf{\Sigma}_{\varepsilon}),
\qquad
\boldsymbol{\eta}_t
\stackrel{i.i.d}{\sim}
N(\bm{0},\mathbf{\Sigma}_{\eta}),
\]
are typically assumed to follow multivariate Gaussian and they can be extended to multivariate Student-$t$ distributions, with covariance matrices
$\mathbf{\Sigma}_{\varepsilon}$ and $\mathbf{\Sigma}_{\eta}$ governing contemporaneous dependence in returns and volatility innovations, respectively.

Under suitable stationarity conditions, the latent volatility process admits the vector MA representation
\begin{equation}
\mathbf{h}_t
=
\bm \mu
+
\sum_{j=0}^{\infty}
\mathbf{\Psi}_j
\boldsymbol{\eta}_{t-j},
\label{eq:mgsv_ma}
\end{equation}
where the coefficient matrices $\{\mathbf{\Psi}_j\}$ are determined by the expansion
\[
\mathbf{G}(B)^{-1}
=
\sum_{j=0}^{\infty}
\mathbf{\Psi}_j B^j.
\]
\indent The multivariate Gegenbauer specification offers several advantages over conventional multivariate SV models. First, it permits the existence of common long-memory and cyclical components that generate persistent co-movements in volatility across assets. Such behaviour is frequently observed in equity indices, exchange rates, commodity prices, and fixed-income markets. Second, cross-correlations in the innovation process $\boldsymbol{\eta}_t$ allow the model to capture volatility spillovers and transmission mechanisms between related markets. Third, different assets may exhibit persistence at distinct cyclical frequencies, enabling the model to represent heterogeneous long-memory structures within a unified framework.

Leverage effects may also be incorporated by allowing contemporaneous dependence between return innovations and volatility innovations. Specifically, one may assume
\[
\mathrm{Cov}
\bigl(
\boldsymbol{\varepsilon}_t,
\boldsymbol{\eta}_t
\bigr)
=
\mathbf{\Sigma}_{\varepsilon\eta},
\]
where non-zero off-diagonal elements permit asymmetric transmission effects both within and across assets. Such a specification accommodates multivariate leverage effects and asymmetric volatility responses to market-wide or asset-specific shocks.

An important extension arises when realized volatility measures are available for multiple assets. In this case, multivariate RGSV (MRGSV) models may be constructed by augmenting the latent volatility dynamics with measurement equations, similar to Eq.~\eqref{eq:rgsv_measurement} and \eqref{eq:rgsv_state} in univariate RGSV model, linking observed realized measures to the underlying volatility processes. The inclusion of high-frequency information can substantially improve estimation accuracy and forecasting performance, particularly in high-dimensional financial systems.

Despite their flexibility, unrestricted multivariate long-memory models can become computationally demanding as the number of assets increases. Consequently, practical implementations often employ factor structures, dynamic correlation specifications, or low-rank representations of the volatility process. Such approaches reduce the dimensionality of the parameter space while preserving the essential features of long memory, cyclical persistence, and cross-sectional dependence.


\section{Generalised ARMA Stochastic Volatility models} \label{ch:5}

Unlike GSV model in which the Gegenbauer process is applied to SV model, this section incorporates the Gegenbauer process in Eq.~\eqref{eq:Gegen Process} to capture the persistence of {\em observations} with spectral peaks that move away from the zero frequency within standard SV model. 
The standard SV model assumes that the volatility process follow the common AR(1) process. We call this model structure the Gegenbauer autoregressive moving average  (GARMA) model.

\subsection{Standard GARMA SV Model}
A GARMA $(p,d,q;u)$ with the Gegenbauer process applied to observation $y_t$ and a standard AR(1) SV model is 
\begin{eqnarray}
\Phi(B)(1 - 2uB + B^2)^d y_t & = &  \Theta(B) \exp\left(\frac{h_t}{2}\right)\varepsilon_t, \quad\varepsilon_t \sim N(0,1),  \label{eq:GARMA_SV1} \\
h_t &= &\mu + \phi (h_{t-1} - \mu) + \eta_t, \qquad \eta_t \sim N(0,\sigma_\eta^2). \label{eq:GARMA_SV2}
\end{eqnarray}

\subsection{The $K$-Factor GARMA SV Model}

The more general 
$k$-factor GARMA model accommodates multiple cyclical long-memory frequencies and is particularly useful for modelling time series that exhibit several persistent cyclical components. 
A $K$-factor GARMA$(p,\mathbf{d},q; \mathbf{u})$ model is defined by
\begin{equation}
\Phi(B)
\prod_{k=1}^{K}
(1-2u_kB+B^2)^{d_k}
y_t
=
\Theta(B)\exp\left(\frac{h_t}{2}\right)\varepsilon_t, \quad\varepsilon_t \sim N(0,1)  \label{eq:KGARMA_SV1}
\end{equation}
where $h_t$ is given by Eq.~\eqref{eq:GARMA_SV2}, $\mathbf{d} = (d_1,...,d_K), \ d_k \in (0,0.5)$ and $\mathbf{u} = (u_1,...,u_K), \ |u_k|\le 1$ for all $k=1, 2, \cdots,K.$

%
\noindent {\bf Autocorrelation Structure.} The ACF behaves asymptotically as
\begin{equation}
\rho(j)
\sim
\sum_{k=1}^{K}
C_k
h^{\,2d_k-1}
\cos(j\omega_k),
\qquad j\rightarrow\infty,
\end{equation}
where $C_k$ are constants depending on the model parameters.
Similarly, the autocovariance function satisfies
\begin{equation}
\gamma(j)
\sim
\sum_{k=1}^{K}
C_k
j^{\,2d_k-1}
\cos(j\omega_k ),
\qquad j\rightarrow\infty.
\end{equation}
This expression demonstrates that the process exhibits oscillatory long-memory behaviour at multiple frequencies. \par
\noindent {\bf Long-Memory Property.} If  at least one $d_k>0,$
then $\sum_{j=-\infty}^{\infty}
|\rho(j)|
=
\infty,$
and the process possesses long memory.
The degree of persistence associated with frequency $\omega_k$ is controlled by the parameter $d_k$. Larger values of $d_k$ correspond to stronger cyclical persistence. \par
\noindent{\bf Special Cases.} They include 
standard GARMA SV model when $k=1$; 
ARFIMA SV model with pole at zero frequency when $u_k=1$; and 
ordinary ARMA$(p,q)$ model when $d_k=0$ for all $k$. \par
\ignore{ 
\noindent{\bf Applications.} The $K$-factor GARMA model is useful in
business-cycle analysis,
seasonal and cyclical economic time series,
hydrological and climatological data,
realized volatility modelling,
long-memory stochastic volatility processes, and 
financial time series exhibiting multiple cyclical frequencies.
We now consider a more general class of stochastic volatility models in which the latent log-volatility process follows a k-factor GARMA long-memory structure, thereby allowing for multiple cyclical long-memory components and richer dependence dynamics.
} 
\noindent{\bf Applications.} The $K$-factor GARMA-SV model provides a flexible framework for modelling financial returns, realised volatility, energy demand, climatological processes, environmental series, and other phenomena exhibiting multiple cyclical long-memory structures.

\section{Estimation Methods} \label{ch:6}
An important consideration in the estimation of SV model is the sampling of the latent log-volatility $h_t$ in Eq.~\eqref{eq:sv_state}, making the likelihood an intractable high-dimensional integral:
\begin{equation}
L(\theta; y_{1:T}) = \int \prod_{t=1}^T p(y_t \mid h_t,\theta)\,p(h_t \mid h_{t-1},\theta)\,dh_{1:T}. \label{eq:integrate h}
\end{equation}
\cite{hunt2022estimation} provided a review of methods including Bayesian, Whittle and Conditional Sum of Squares (CSS) etc. 
This section discusses the ideas of these methods and other methods including Quasi-Maximum Likelihood (QML), Simulated Maximum Likelihood (SML), and Generalized Method of Moments (GMM) methods, etc. We consider both standard SV, SVL and GARMA SV models.


\subsection{Bayesian Estimation}

Bayesian inference is performed via MCMC methods using a data augmentation scheme. Priors are chosen to reflect empirical knowledge and ensure stationarity. 
The joint posterior factorizes as
\begin{eqnarray*}
    p(\theta, h_{1:T} \mid y_{1:T})
& \propto & 
p(\theta)\, p(\eta_1 \mid \theta)
\prod_{t=2}^T p(\eta_t \mid \eta_{1:t-1}, \theta)
\prod_{t=1}^T p(y_t \mid \eta_{1:t}, \theta), \\
\mbox{where} \hspace{10mm}
    p(\eta_t \mid \eta_{1:t-1},\theta ) & = &  p(\eta_t\mid \theta) = \varphi(\eta_t; \,0,\sigma_\eta^2), \quad p(y_t \mid \eta_{1:t}, \theta) = \varphi(y_t;0,\exp(\mathbf{G}(B)^{-1}\eta_t)+\mu), \hspace{20mm}
\end{eqnarray*} 
and $\varphi(y; \,\mu,\sigma^2)$ is the normal density function with mean $\mu$ and variance $\sigma^2$.


Some simulation-based methods including importance sampling and
MCMC are necessary. To ensure efficient sampling of model parameters and the latent volatilities, mixture MCMC and hierarchical approaches provide some efficient latent parameter sampling. This section summarizes a few classical and foundational works in Bayesian SV models such as mixture MCMC  
\citep{jacquier2002bayesian,kim1998stochastic}. We also include one important work for GARMA SV model by \cite{phillip2018bayesian}.

The use of scale mixtures of normals maintains computational tractability for models with heavy tails distribution. \cite{jacquier2002bayesian} explored Student-$t$ errors for $\varepsilon_t$ to model heavy tails and developed Bayesian MCMC methods for SVL model via data augmentation. Their MCMC algorithm combines Gibbs and Metropolis-Hastings steps with careful blocking to improve mixing. Moreover, \cite{omori2008block} also proposed block sampler for the latent volatility $h_t$ and posterior mode estimation for $\eta_t$ in asymmetric stochastic volatility (ASV) models. The core algorithm has been implemented in the {\tt CRAN} package {\tt ASV}, making it accessible for both replication and extension. This  framework remains a benchmark method for SVL models, particularly when full Bayesian inference is desired and computational resources permit.

Moreover, \cite{kastner2014ancillarity} contributed a scalable and robust solution for Bayesian estimation of univariate SVL models through the development of the R package {\tt stochvol}. \cite{hosszejni2021modeling} applied {\tt stochvol} in the multivariate SV models. 
A key advantage of {\tt stochvol} is its comprehensive documentation, including an extensive suite of vignettes, diagnostic tools, and trace plots, which facilitate  reproducibility and posterior predictive model checking. These features make the package accessible to both practitioners and researchers. 
Overall, {\tt stochvol} provides a robust, user-friendly, and computationally efficient framework for Bayesian inference in SVL models, bridging the gap between theoretical modelling and practical application.

Besides,  {\tt BUGS} and {\tt Stan} are user-friendly programs to implement efficient posterior sampling by specifying only the data model and priors. In particular, Section~\ref{sec:GSVapp} demonstrates the application of LMSV models implemented using  the  R {\tt Stan} package and the programs are provided in the  Appendix B.

\subsubsection{Mixture approximation to log square errors for standard SV models} \label{sec:mix approx}
\cite{kim1998stochastic} proposed a Bayesian MCMC estimation scheme for the standard SV and SVL model ( Eq.~\eqref{eq:sv_obs},  \eqref{eq:sv_state} and \eqref{eq:leverage_model}) using approximation by normal mixtures and joint sampling of latent volatility. 
Taking logs of squared returns, we have
\begin{equation}
\log y_t^2 = h_t + \log \varepsilon_t^2, \label{eq:log y2}
\end{equation}
where $\log \varepsilon_t^2$ is non-Gaussian. The challenge arises from the nonlinearity in $\log \varepsilon_t^2$. \cite{kim1998stochastic} introduced a computationally feasible Bayesian estimation method using a 
\emph{mixture-of-normals approximation} to $\log \varepsilon_t^2$ and applied a
seven-component Gaussian mixture to approximate the distribution of $\log \varepsilon_t^2$:
\begin{align}
\log(\varepsilon_t^2) \approx \sum_{j=1}^7 \pi_j \, N(m_j, v_j), \label{eq:log e2}
\end{align}
where $\pi_j, m_j, v_j$ are precomputed constants. 

Let 
$s_t \in \{1,\ldots,7\}$ be the indicator of the latent normal component at time $t$. 
Conditional on $\{s_t\}$, the model becomes approximately linear-Gaussian, allowing
multi-move sampling of $\{h_t\}$ using Forward-Filter Backward-Sampling (FFBS). Then the latent volatilities $\{h_t\}$ can be sampled jointly using the \emph{Carter--Kohn} or \emph{Durbin--Koopman} simulation smoother which greatly improves mixing and computational efficiency.

The Gibbs sampler alternates between
sampling mixture indicators $\{s_t\}$ given $h_t$ and parameters, sampling $h_{1:T}$ jointly from the Gaussian conditional, and sampling parameters $(\mu, \phi, \sigma_\eta^2)$ from their conditional posteriors. For SVL model, \cite{omori2007stochastic} approximated the joint distribution of the outcome and volatility innovations by a suitably constructed ten-component mixture of bivariate normal distributions.



\ignore{ 
\item Chesney and Scott (1989) and Hull and White (1987) proposed continuous-time option pricing formulations. Earlier continuous-time models by Chesney and Scott (1989) and Hull and White (1987)
introduced stochastic volatility dynamics within the Black--Scholes option pricing framework.

Let the asset price $S_t$ evolve as
\begin{align}
\frac{dS_t}{S_t} &= \mu \, dt + \sqrt{v_t} \, dW_t^{(1)}, \\
dv_t &= \kappa (\theta - v_t)\, dt + \sigma_v \sqrt{v_t}\, dW_t^{(2)},
\end{align}
where $\mathrm{Cov}(dW_t^{(1)}, dW_t^{(2)}) = \rho \, dt$.

Here $v_t$ is the instantaneous variance process following a mean-reverting square-root (CIR) process.
The correlation $\rho$ again generates leverage effects.
The stochastic variance makes implied volatilities depend on maturity and strike, resolving key empirical limitations of the Black--Scholes model.

Hull and White (1987) derived approximate option pricing formulas under this setting
and showed that stochastic volatility introduces implied volatility smiles consistent with observed market data.
} 

\ignore{ 
\subsubsection{Methodological advances}
This section compares four key methodological contributions to Bayesian estimation for stochastic volatility (SV) models:
\begin{enumerate}
  \item \cite{andrieu2010particle} unified sequential Monte Carlo (SMC) and MCMC by introducing the particle MCMC (PMCMC) framework, which allows the use of particle filters within
MCMC algorithms to handle SV models.

For the generic state-space model:
\begin{align}
x_t &\sim p(x_t \mid x_{t-1}, \theta), \\
y_t &\sim p(y_t \mid x_t, \theta),
\end{align}
the likelihood
\[
p(y_{1:T} \mid \theta) = \int p(y_{1:T}, x_{1:T} \mid \theta)\,dx_{1:T}
\]
is intractable. PMCMC replaces it with an unbiased particle filter estimate $\hat{p}(y_{1:T} \mid \theta)$.

The resulting \emph{Particle Marginal Metropolis–Hastings (PMMH)} algorithm samples
$\theta$ using the acceptance probability:
\begin{align}
\alpha = \min\!\left(1, 
\frac{p(\theta^\star)\hat{p}(y_{1:T}\mid \theta^\star) q(\theta^{(i-1)} \mid \theta^\star)}
{p(\theta^{(i-1)})\hat{p}(y_{1:T}\mid \theta^{(i-1)}) q(\theta^\star \mid \theta^{(i-1)})}
\right).
\end{align}

This allows exact Bayesian inference for SV models without linear-Gaussian assumptions.
For example, the SV model with leverage or Student-$t$ innovations can be handled via particle filters
while retaining correct stationary distribution.
  \item Kastner and Frühwirth-Schnatter (2014, 2017): efficient ancillarity-sufficiency interweaving MCMC for SV.
\end{enumerate}
} 

\ignore{ 
\subsubsection{Efficient MCMC Samplers  for standard SV models}

\cite{yu2011center} improved MCMC efficiency for standard SV models through the {\em Ancillarity–Sufficiency Interweaving Strategy (ASIS)} and parameterisation choices. \cite{kastner2014ancillarity} considered centered and non-centered forms:
\begin{align}
\text{Centered: } \quad & h_t = \mu + \phi(h_{t-1} - \mu) + \sigma_\eta \eta_t, \\
\text{Non-centered: } \quad & h_t = \mu + \sigma_\eta z_t, \quad z_t = \phi z_{t-1} + \eta_t,
\end{align}
where $\eta_t \sim N(0,1)$. The two parameterisations exhibit complementary mixing behaviour.
ASIS alternates between them within each MCMC iteration: \par 
\begin{enumerate}
  \item Sample in centered form for parameters like $\phi$.
  \item Transform to non-centered form for $\sigma_\eta$ and $\mu$ updates.
\end{enumerate} \par \vspace{-2mm}
} 

\ignore{ 
\subsection{Variational Bayes for Factor Stochastic Volatility}

For high-dimensional factor SV models
\begin{align}
y_t &= \Lambda f_t + \varepsilon_t, \qquad \varepsilon_t \sim \mathcal{N}(0, \Sigma_t), \\
f_t &\sim \mathcal{N}(0, H_t),
\end{align}
where both $\Sigma_t$ and $H_t$ evolve via SV processes, MCMC becomes computationally expensive.
Recent work (circa 2021) applies \textbf{Variational Bayes (VB)} approximations, factorising the posterior:
\[
p(\theta, f_{1:T}, h_{1:T} \mid y_{1:T})
\approx
q_\lambda(\theta)\, q_\lambda(f_{1:T})\, q_\lambda(h_{1:T}),
\]
and optimising the evidence lower bound (ELBO):
\[
\text{ELBO}(\lambda) = 
\mathbb{E}_{q_\lambda}\!\left[ \log \frac{p(y_{1:T}, f_{1:T}, h_{1:T}, \theta)}{q_\lambda(f_{1:T}, h_{1:T}, \theta)} \right].
\]

VB offers scalable inference for large-dimensional financial or macroeconomic SV systems,
trading off some posterior accuracy for computational speed.

Kastner \& Frühwirth-Schnatter (2014, 2017) optimised MCMC efficiency through parameterisation strategies. Variational Bayes offers scalable alternatives for high-dimensional, factor-based SV structures.

} 





\subsubsection{Bayesian GARMA SV model}
A sampling schemes for the $(1,d,0; u)$ GARMA SV model defined in Eq.~\eqref{eq:GARMA_SV1} and \eqref{eq:GARMA_SV2} was proposed by \cite{phillip2018bayesian} who derived all  posterior distributions. This section aims to provide the basic implementation idea but refers to \cite{phillip2018bayesian} for technical details of some posterior distributions. They wrote the model as 
\begin{equation}
y_t = \mu_y + \phi_y y_{t-1}
    + \sum_{j=0}^{J_t^{*}} \lambda_j \varepsilon_{t-j},
\qquad \mbox{where} \qquad
J_t^{*} = \min(t, J),\ | \phi | < 1,
\end{equation}
and ${\rm E}(y_t)=\mu_y/(1-\phi_y)$.  In the matrix representation, it is given by
$
\bm Y = \bm X \bm \Xi + \bm G_J \bm \varepsilon,
$
where
\[
\bm Y =
\begin{pmatrix}
y_1 \\
y_2 \\
\vdots \\
y_T
\end{pmatrix},
\quad
\bm X =
\begin{pmatrix}
1 & y_0 \\
1 & y_1 \\
\vdots & \vdots \\
1 & y_{T-1}
\end{pmatrix},
\quad
\bm \Xi =
\begin{pmatrix}
\mu_y\\[4pt]
\phi_y
\end{pmatrix},
\quad
\bm \varepsilon =
\begin{pmatrix}
\varepsilon_1 \\
\vdots \\
\varepsilon_T
\end{pmatrix}, \quad
\bm \varepsilon \sim N(\bm 0, \bm V),
\quad
\bm V = \operatorname{diag}(e^{h_1}, \ldots, e^{h_T}), \quad \mbox{and}
\]
\[
\bm G_J = \left(
\begin{array} {ccccccc} \vspace{-2.5mm} 
1      & 0      & 0  & \dots & \ddots    & \cdots & 0 \\ \vspace{-2.5mm}
\lambda_1 & 1    & 0 & \dots & \ddots   & \cdots & 0 \\ \vspace{-2.5mm}
\lambda_2 & \lambda_1 & 1 & \dots & \ddots     & \cdots & 0 \\ \vspace{-.5mm}
\vdots & \lambda_2 & \lambda_1 & \dots & \ddots & \dots & \vdots \\ \vspace{-2.5mm}
\lambda_J & \vdots & \lambda_2 & \dots & \ddots & \dots & \vdots \\ \vspace{-2.5mm}
0      & \lambda_J & \vdots & \dots & 0 & 0     & 0 \\ \vspace{-2.5mm}
\vdots & 0 & \lambda_J & \dots  & 1 & 0   & 0 \\ 
\vdots & \vdots & 0 & \dots & \lambda_1 & 1 & 0 \\ 
0      & 0      & 0 & \dots & \lambda_2 & \lambda_1 & 1
\end{array} \right). 
\]
Since $\bm Y\mid\bm \Xi, \bm h, \bm G_J \sim N(\bm X \bm \Xi,\, \bm G_J \bm V \bm G_J^{\top})$,
$|\bm G_J| = 1$, so that $|\bm \Gamma| = |\bm G_J \bm V \bm G_J^{\prime}|-\exp\!\left(\sum_{t=1}^T h_t\right)$, the log-likelihood is 
\begin{equation}
\log f(\bm Y \mid \bm \Xi, \bm h, \bm G_J)
= -\frac{T}{2}\log(2\pi)
  - \frac{1}{2}\sum_{t=1}^{T} \bm h_t
  - \frac{1}{2} (\bm Y - \bm X \bm \Xi)^\top \Gamma^{-1} (\bm Y - \bm X \bm \Xi).
\end{equation}
The independent priors are
\begin{eqnarray*}
p(\bm \Xi, u, d, \mu, \phi, \sigma^{2})
& = & p(\bm \Xi)\, p(u)\, p(d)\, p(\mu)\, p(\phi)\, p(\sigma_\eta^{2}) \\
 \mbox{where} \quad
\bm \Xi \sim N_2(\bm \mu_{\Xi}, \bm \Sigma_{\Xi})\,\mathbf{1}(|\bm \Xi| < 1),
\quad 
\mu \sim N(\mu_{\mu},  \sigma_{\mu}^2), & & \hspace{-3mm}
\phi \sim N(\mu_{\phi}, \sigma_{\phi}^2)\,\mathbf{1}(|\phi|<1),
\quad \mbox{and} \quad
\sigma^2_\eta \sim IG\Big(\frac{a}{2},\frac{b}{2} \Big). \hspace{8mm}
\end{eqnarray*}
For the memory parameters, the priors are
\[
u \sim N(\mu_u, \sigma_u^2)\,\mathbf{1}_{ud},
\qquad \mbox{and} \qquad
d \sim N(\mu_d, \sigma_d^2)\,\mathbf{1}_{ud},
\]
where 
$\mathbf{1}_{ud}
= \mathbf{1}\!\left(
\{-1 < u < 1,\ 0 < d < 0.5\}
\ \cup\
\{|u| = 1,\ 0 < d < 0.25\}
\right)$ and $\mathbf{1}(E)$ is an indicator function of event $E$.
The posterior sampler is  a combination of Gibbs sampling and Metropolis-within-Gibbs to sample the full conditional posterior
distributions with 6 blocks, namely, $\bm \Xi, \bm \varepsilon, (\mu,\phi), \sigma_\eta^2, (u,d)$ and $\mathbf{h}$. 

Let $\bm Y^{*} = \bm X^{*} \bm \Xi + \bm \varepsilon$,
 where $\bm Y^{*} = \bm G_J^{-1} \bm Y,\quad
\bm X^{*} = \bm G_J^{-1} \bm X$, such that
$\bm Y^{*} \sim N(\bm X^{*}\bm \Xi,\; \bm V)$. Hence, the posterior distribution of \(\bm \Xi\) is
\begin{equation}
\bm \Xi \mid u, d, \mathbf{h}
\sim N_2\!\left(
\left(\bm X^{*'} \bm V^{-1} \bm X^{*} + \bm \Sigma_{\Xi}^{-1}\right)^{-1}
\bm X^{*'} \bm V^{-1} \bm Y^{*},
\;
\left(\bm X^{*'} \bm V^{-1} \bm X^{*} + \bm \Sigma_{\Xi}^{-1}\right)^{-1}
\right)
\mathbf{1}(|\bm \Xi|<1). \label{eq:Xi}
\end{equation}
Sampling from Eq.~\eqref{eq:Xi} requires draws from a truncated bivariate normal distribution.  Once \(\bm \Xi=(\mu_y,\phi_y)'\) is sampled, the volatility innovations follow
$
\bm \varepsilon = \bm G_J^{-1}(\bm Y - \bm X \bm \Xi)
$
and the distribution is approximated using mixtures of linear Gaussian models in  Eq.~\eqref{eq:log e2}. For the sampling of \(\mu\),
\begin{eqnarray}
\mu \mid \mathbf{h}, \phi, \sigma^{2}
& \sim &
N\!\left(
V_{\mu}
\left(
\frac{(1-\phi^{2})h_1 + (1-\phi)\sum_{t=1}^{T-1}(h_{t+1}-\phi h_t)}{\sigma_\eta^{2}}
+
\frac{\mu_{\mu}}{\sigma_{\mu}^{2}}
\right),
\;
V_{\mu}
\right), \label{eq:Vmu} \\
\mbox{where} \hspace{20mm}
V_{\mu}
& = & 
\left(
\frac{1-\phi^{2} + (T-1)(1-\phi)^{2}}{\sigma_\eta^{2}}
+
\frac{1}{\sigma_{\mu}^{2}}
\right)^{-1}. \nonumber \hspace{50mm}
\end{eqnarray}
Sampling \(\phi\) is via Metropolis–Hastings. Given current value \(\phi^{(m-1)}\), propose
\[
\phi^{*} \sim N(\hat{\phi}, \hat{V}_{\phi}),
\qquad \mbox{where} \qquad 
\hat{\phi}
=
\frac{\sum_{t=1}^{T-1}(h_{t+1}-\mu)(h_t-\mu)}
     {\sum_{t=1}^{T-1}(h_t-\mu)^2},
\quad \mbox{and} \quad
\hat{V}_{\phi}
= \frac{\sigma_\eta^{2}}
       {\sum_{t=1}^{T-1}(h_t-\mu)^2}.
\]
If \(|\phi^{*}|<1\), accept it with probability $\min\{1,\; \rho\}$ where
\[
\rho = \exp\{ g(\phi^{*}) - g(\phi^{(m-1)})\}, \qquad
g(x)
=
\log p(x)
+ \frac12 \log(1-x^{2})
- \frac{(h_1-\mu)^{2}(1-x^{2})}{2\sigma_\eta^{2}},
\]
and \(p(\cdot)\) is the prior density of \(\phi\).

Assuming the conjugate prior \(\sigma_\eta^{2} \sim IG(a,b)\), the posterior distribution of \(\sigma_\eta^2\) is
\[
\sigma_\eta^{2} \mid \mathbf{h}, \mu, \phi
\sim
IG\!\left(
\frac{T + a}{2},
\;
\frac{
b +
( h_1 - \mu )^{2}(1-\phi^{2})
+
\sum_{t=1}^{T-1}
\left[ h_{t+1}-\mu - \phi(h_t-\mu) \right]^{2}
}{2}
\right).
\]
For the posterior sampling of \(u\) and \(d\), the joint posteriors of \(u\) and \(d\) are non-conjugate and require an independence-chain Metropolis–Hastings algorithm. \par \noindent
{\em Step 1:} Compute the log posterior modes, \(\tilde{u}\) and \(\tilde{d}\), by maximizing
\begin{eqnarray*}
\log p_u(u\mid d,\bm \Xi,\mathbf{h}) & = & 
\log f(\bm Y\mid d,\bm \Xi,\mathbf{h}) +
\log N(\mu_u, \sigma_u^{2})\, \mathbf{1}_{ud}, \\
\log p_d(d\mid u,\bm \Xi,{\bf h})
& = & \log f(\bm Y\mid u,\bm \Xi,\mathbf{h})
+
\log N(\mu_d, \sigma_d^{2})\, \mathbf{1}_{ud}.
\end{eqnarray*} 
{\em Step 2:} Sample $u^{*}$ ($d^{*}$) from proposal $N(\tilde{u},\; c_u^{2} V_u)$ $\big(N(\tilde{d},\; c_d^{2} V_d)\big)$ with proposal density \(q_u\) ($q_d$) where \(c_u\) ($c_d$) is the scale parameter and $V_u$ $(V_d)$ is derived similar to $V_\mu$  in Eq.~\eqref{eq:Vmu}. See \cite{phillip2018bayesian}  for details of $c_u$ ($c_d$). \par
\noindent {\em Step 3.} Reject \(u^{*}\) ($d^{*}$) unless
\[
\{ -1 < u^{*} < 1,\ 0 < d < 0.5 \}
\ \cup\
\{ |u^{*}| = 1,\ 0 < d < 0.25 \}.
\]
Otherwise, accept \(u^{*}\) with probability (for $d^*$, replace $p_u,q_u,u^{(m)}$ with $p_d,q_d,d^{(m)}$)
\[
\varpi
=
\min\left\{
1,\;
\frac{p_{u}(u^{*}\mid d, \bm \Xi, \mathbf{h})\, q_{u}(u^{(m)})}
     {p_{u}(u^{(m)}\mid d, \bm \Xi, \mathbf{h})\, q_{u}(u^{*})}
\right\}.
\]
{\em Step 4.}
Repeat Steps 2–3, replacing \(d\) by \(d^{*}\) and \(u^{*}\) by \(u\).
If \(u^{*}\) and \(d^{*}\) are accepted, update
\[
u^{(m+1)} = u^{*},
\qquad
d^{(m+1)} = d^{*},
\]
and construct the updated \(\bm G_{J}\) using the new Gegenbauer parameters. Lastly, the multi-move algorithm is used to sample \(\mathbf{h}\). 
Details if the posterior sampling can be found in Appendix B of \cite{phillip2018bayesian}. The global MCMC procedure is repeated until convergence to the true posterior distribution of all parameters.

\subsection{Likelihood based methods}
\subsubsection{Quasi-maximum likelihood
estimation}

\subsubsection*{1. Standard SV model}
The quasi-maximum likelihood estimation (QMLE) of standard SV models was first proposed by \cite{nelson1988time} using Kalman filter approximation to the distribution of $\log y_t^2$. The SV model can be written as
\begin{eqnarray}
\log y_t^{2} = z_t=
\mu +h_t + \log \varepsilon_t^2, & & \hspace{-3mm} h_t= \phi h_{t-1} + \eta_t, \quad \eta_t \sim N(0,\sigma_\eta^2). \label{eq:log y2} \\
\mbox{where} \hspace{5mm}
\log \varepsilon_t^2 \sim \log \chi^2_1 \approx N(-1.27, \pi^2/2), & & \hspace{-3mm} {\rm E}(\log \varepsilon_t^2)= \psi(0.5) - \log (0.5) \approx -1.27, \quad 
 \mbox{if} \quad \varepsilon_t \sim N(0,1), \hspace{10mm} \label{eq:xi mean and var} 
 \end{eqnarray}
${\rm E}\big(\log y_t^2 \big) = -1.27 + \mu/(1-\phi)$
since ${\rm E}(h_t)=\mu\phi/(1-\phi)$ and ${\rm E}(\log \varepsilon_t^2)=-1.27$.  
The Kalman filter is then used to obtain the prediction error decomposition form of the Gaussian likelihood. 
The QML estimates which maximise the Gaussian quasi log-likelihood are
\[
\hat{\bm \theta}_{\mathrm{QML}}
=
\arg\max_{\theta \in \Theta}
\ell_{\mathrm{QML}}(\bm \theta) \quad \mbox{where} \quad \ell_{\mathrm{QML}}(\bm \theta)
= -\frac{1}{2}\sum_{t=1}^{T}
\left[
\log(2\pi) + \log\big( \operatorname{Var}(v_t) \big) + \frac{v_t^{2}}{\operatorname{Var}(v_t)}
\right],
\]
$\bm \theta=(\mu,\phi,\sigma^2_\eta)$, and the Kalman filter prediction errors $
v_t = z_t - \hat{z}_{t \mid t-1}$
The termed ``quasi'' refers to the fact that  the true distribution is $\log \chi^2$ instead of  Gaussian. \cite{ruiz1994quasi} analysed asymptotic and finite-sample properties of a QML estimator for SV.  


\subsubsection*{2. Gegenbauer SV model} 
\ignore{   
transformation is first applied to  replace the nonlinear observation equation with
\begin{align} \label{eq:obs}
\log\!\big(y_t^{\,2}\big) &= h_t + \xi_t, &
\xi_t &= \log\!\big(\varepsilon_t^{\,2}\big),
\end{align}
and treats $\xi_t$ as Gaussian white noise, even though it is not.
}  
The GSV model is given by Eq.~\eqref{eq:gsvMean} and \eqref{eq:gsvVar} 
setting $\Phi(B)=\Theta(B)=1$ for simplicity.
Defined again the transformed series $
z_t = \log y_t^{\,2}$, 
$z_t$ is modeled as
\begin{equation}
\label{eq:qml-rf}
z_t \;=\; \mu +\bigl(1 - 2uB + B^2\bigr)^{-d}\eta_t + \xi_t ,
\end{equation}
where $\xi_t=\log \varepsilon_t^2$, 
$\eta_t$ is a short-memory innovation and the parameters vector is $\theta = (\mu,\phi,\sigma_\eta^2,u,d)$.
To estimate $(d,u)$: \par
\noindent {\em Step 1: Fractional differencing approximation:} 
The fractional operator in Eq.~\eqref{eq:GegenCoeff} is approximated via truncation by replacing the infinite sum with finite sum to order $J$, that is, $\bigl(1 - 2uB + B^2\bigr)^{-d}=\sum_{j=0}^{J} \lambda_j\, B^{j}$. 
Results are sensitive to choice of truncation order $J$. \par
\noindent{\em Step 2: Gaussian quasi-likelihood:} Treating the model as Gaussian, the QML estimates $\hat{\bm \theta}_{\mathrm{QML}}$ maximizes
\begin{equation}
\label{eq:qml-like}
\ell_{\mathrm{QML}}(d,u)
\;=\;
-\frac{1}{2}
\Bigl[
\log \lvert \bm \Sigma(d,u) \rvert
\;+\;
\bigl(\bm{z}-\mu\bm{1}\bigr)^{\!\top}
\,\bm \Sigma(d,u)^{-1}\,
\bigl(\bm{z}-\mu\bm{1}\bigr)
\Bigr],
\end{equation}
where $\bm{z}=(z_1,\dots,z_T)^\top$ and $\bm \Sigma(d,u)$ is the implied covariance matrix under the truncated fractional filter in Eq.~\eqref{eq:GegenCoeff}. 
In practice, choose a grid $u \in [-1,1]$ (or use numerical optimization over this interval). For each $u$, maximize $\ell_{\mathrm{QML}}(d,u)$ with respect to $d$. Then select $(\hat d, \hat u)$ that maximises the QML objective in Eq.~\eqref{eq:qml-like}.

However, since the induced long-range dependence is truncated, the estimation of $d$ and $u$ is biased toward zero due to measurement error $\xi_t$ in Eq.~\eqref{eq:xi mean and var} which flattens the spectral peak. Moreover, when $d$ is small, the likelihood surface is flat in $u$. Hence, QML method is  less efficient and struggles particularly when jump components are present. 

\subsubsection{Simulated Maximum Likelihood}
A comparable approach is the Simulated Maximum Likelihood (SML) which approximates the latent volatility distribution by drawing sequentially random samples of the latent volatility used to integrate out the latent volatility in approximating the likelihood function.   
\cite{golightly2006bayesian} applied  sequential MCMC as a powerful framework for updating beliefs over time as new data becomes available. The method relies on particle filtering methods, particularly, in case of jumps and correlation \citep{pitt2014simulated}. It is especially useful in dynamic systems, online learning, and time series analysis. \cite{peiris2016generalized} applied SML to estimate the GARMA SV model. 
\cite{liesenfeld2006classical} proposed efficient importance sampling.


The exact likelihood involves integrating out the latent volatility $h_{1:T}$ in Eq.~\eqref{eq:integrate h}
which is intractable for long-memory models like GSV.
The SML method approximates the likelihood by Monte Carlo integration:
\[
\widehat{L}(\theta; y_{1:T}) \approx \frac{1}{S}\sum_{s=1}^S \prod_{t=1}^T p(y_t \mid h_t^{(s)},\theta),
\]
where the simulated latent volatility paths $h_t^{(1:S)}$ from the model are:
\[
h_t^{(s)} = \mu + \sum_{j=1}^J \lambda_i(u,d)\,(h_{t-i}^{(s)}-\mu) + \eta_t^{(s)}, \qquad \eta_t^{(s)} \sim N(0,\sigma_\eta^2),
\]
and $\lambda_i(u,d)$ are defined in Eq.~\eqref{eq:GegenCoeff}. 
In practice, one should simulate $S$ paths of $h_{1:T}^{(s)}$ using $(u,d)$ and the truncated Gegenbauer filter and compute the simulated log-likelihood $\widehat{\ell}_{\mathrm{SML}}(\theta)$ for candidate $\theta$. The SML estimator solves:
\[
\hat{\theta}_{\mathrm{SML}} = \arg\max_{\theta} \; \widehat{\ell}_{\mathrm{SML}}(\theta), \quad \mbox{where} \quad \widehat{\ell}_{\mathrm{SML}}(\theta) = \log \widehat{L}(\theta; y_{1:T}) = \log \Bigg( \frac{1}{S}\sum_{s=1}^S \prod_{t=1}^T p(y_t \mid h_t^{(s)},\theta) \Bigg)
\]
via numerical optimization (e.g., quasi-Newton).
\ignore{  
\subsubsection*{4. Practical Algorithm}
In practice, the procedures are
\begin{enumerate}
    \item Simulate $S$ paths of $h_{1:T}^{(s)}$ using $(u,d)$ and the truncated Gegenbauer filter.
    \item Compute $\widehat{\ell}_{\mathrm{SML}}(\theta)$ for candidate $\theta$.
    \item Maximize $\widehat{\ell}_{\mathrm{SML}}(\theta)$ via numerical optimization (e.g., quasi-Newton).
\end{enumerate}
} 
In this case, $u$ is estimated via periodogram peak and $d$ via local Whittle likelihood as described in the next section. 

\subsubsection{Whittle likelihood} \label{sec:Whittle}
\ignore{ 
\textbf{Key Features of CLS:}
\begin{itemize}
    \item Works in the time domain using conditional mean approximation.
    \item Computationally simpler than likelihood-based methods.
    \item Requires truncation of the fractional operator.
    \item Sensitive to choice of truncation order $K$.
\end{itemize}
}  
The Whittle likelihood method transforms the observed time series from the time domain to the frequency domain using the discrete Fourier transform. It then approximates the Gaussian likelihood by a function of the periodogram and the model's spectral density, substantially reducing the computational burden while retaining asymptotic efficiency for stationary Gaussian processes.
\cite{peiris2017generalized} applied the Wittle likelihood method to estimate the GSV model defined in Eq.~\eqref{eq:gsvMean} and \eqref{eq:gsvVar}. \citep{hunt2021general} applied method to estimate the GARMA model defined in Eq.~\eqref{eq:GARMA_SV1} without SV specification  and developed the {\tt garma} package. 

For a stationary process with spectral density $f_\theta(\lambda)$, the Whittle likelihood is:
\[
\ell_W(\theta) = -\frac{1}{4\pi} \int_{-\pi}^{\pi} \left[ \log f_\theta(\omega) + \frac{I_p(\omega)}{f_\theta(\omega)} \right] \, d\omega,
\]
where $\theta = (d,u,\mu)$, $I_p(\omega)$ is the periodogram of the observed series and $f_\theta(\omega)$ is the theoretical spectral density under parameter $\theta$. It is approximated by a discrete sum over Fourier frequencies:
\[
\ell_W(\theta) \approx \frac{2\pi}{T} \sum_{j=1}^{[T/2]} \left[ \log f_\theta(\omega_j) + \frac{I_p(\omega_j)}{f_\theta(\omega_j)} \right], 
\]
where $\omega_j = \frac{2\pi j}{T}$ is the \(j\)th Fourier frequency, and the spectral density and periodogram are respectively
\[
f_\theta(\omega_j) = \big(\cos \, \omega_i - u \big)^{-2d}, 
\quad \mbox{and} \quad
    I_p(\omega_j) = \frac{1}{2\pi T} \left| \sum_{t=1}^{T} y_t e^{-i \omega_j t} \right|^2, \quad j = 1, \ldots, \Big[\frac{T}{2} \Big]. 
    \]
For GSV model, replace $y_t$ with $z_t = \log y_t^2$. To estimate $d$ and $u$, minimize the Whittle objective $-\ell_W(\theta)$ over $(d,u)$ using numerical optimization (e.g., Newton-Raphson or quasi-Newton). Alternatively, perform a grid search for $u \in [-1,1]$ and optimize $d$ for each $u$. 

To estimate $(\mu,\phi, \mathbf{h})$ in the GARMA SV model, SML with particle filtering is used. The procedures are to first estimate $\hat x_t$ after filtering the GARMA mean from $y_t$, form the standard SV model using $\hat x_t$ in Eq.~\eqref{eq:sv_obs} and \eqref{eq:sv_state} and estimate $(\mu, \phi, \mathbf{h})$ via standard SV model using methods as Forward Filtering Backward Sampling (FFBS) in Bayesian MCMC  in Section~\ref{sec:mix approx}. 
However, the method is an approximation and can be biased in small samples as well as spectral mis-specification. 


\subsubsection{Generalised method of moments}
For SV models, the latent volatility makes direct likelihood evaluation difficult, but we can derive moment conditions.
\ignore{ 
\subsection*{3. Moment Conditions}
For the SV model
\[
y_t = \exp\!\left(\frac{h_t}{2}\right)\varepsilon_t, \qquad
h_t = \mu + \phi(h_{t-1}-\mu)+\eta_t,
\]
with $\varepsilon_t \sim N(0,1)$ and $\eta_t \sim N(0,\sigma_\eta^2)$, 
} 
Consider again the transformed series $z_t = \log y_t^2$. The theoretical autocovariances depend on $(u,d)$:
\[
\gamma_m(u,d) = \text{Cov}(z_t, z_{t-m}) \propto \sum_{j=0}^{\infty} \lambda_j(u,d) \, \lambda_{j+m}(u,d),
\]
where $m=1,\dots,\mathfrak{M}$ and  $\lambda_{j}(u,d)$ are coefficients from Eq.~\eqref{eq:GegenCoeff}.
Sample autocovariances are
\[
\hat{\gamma}_m = \frac{1}{T}\sum_{t=m+1}^{T} (z_t - \bar{z})(z_{t-m} - \bar{z}), \qquad \bar{z} = \frac{1}{T}\sum_{t=1}^{T} z_t.
\]
Hence, the moment conditions are
$
g(u,d) = \big(\hat{\gamma}_1 - \gamma_1(u,d), \ 
\hat{\gamma}_2 - \gamma_2(u,d), \ 
\dots , \ 
\hat{\gamma}_{\mathfrak{M}} - \gamma_{\mathfrak{M}}(u,d) \big)^\top
$ and 
the GMM estimator solves:
\[
(\hat{u},\hat{d}) = \arg\min_{u,d} \; J(u,d), \qquad
J(u,d) = g(u,d)^\top \bm W g(u,d),
\]
where $\bm W$ is a positive-definite weighting matrix, chosen as $\bm W = \widehat{\bm \Omega}^{-1}$, the inverse of the estimated covariance of $g(u,d)$.
In practice, more lags ${\mathfrak{M}}$ provide more information about the long-memory and cyclical behaviour and ${\mathfrak{M}}=5$ to 10 is suggested. 
\ignore{ 
\subsubsection*{3. Practical Steps}
\begin{enumerate}
    \item Compute sample autocovariances $\hat{\gamma}_k$ for $k=1,\dots,m$.
    \item Compute theoretical autocovariances $\gamma_k(u,d)$ using Gegenbauer expansion.
    \item Minimize $J(u,d)$ numerically (grid search for $u$, nonlinear optimization for $d$).
\end{enumerate}
} 

\section{Numerical demonstration} \label{ch:7}
This section provides numerical demonstrations of GARMA and GSV models implemented via user-friendly {\tt garma} and {\tt Stan} R packages (in Appendix A1 and B2-3 respectively). 

\subsection{GARMA model using garma package}
We estimates standard GARMA ($K=1$) and two-factor GARMA  ($K=2$) models. See the Appendix for the R codes. We note that there is no packages to estimate GARMA SV model. But once the GARMA component for returns is estimated, the volatility model parameters can be estimated using the procedures described by the end of Section~\ref{sec:Whittle}.

\subsubsection{One-factor GARMA}
We analyse three data sets, namely the air passenger data, the sunspot data and the Southern Oscillation Index data and one simulated data set for the GARMA model in Eq.~\eqref{eq:GARMA_SV1}  and $K$-factor GARMA model in Eq.~\eqref{eq:KGARMA_SV1} with $\exp(h_t)=\sigma^2$. 
The three datasets represent diverse applications: an economic transportation series, a geophysical solar activity record, and a climate variability index. Each exhibits pronounced cyclical behaviour at different time scales, making them suitable benchmarks for evaluating GARMA models. 

The first dataset \citep{box2015time} contains the monthly totals of international airline passengers (in 1000) from January 1949 to December 1960. The series is characterized by a pronounced upward trend and marked seasonal variation, and is therefore widely used for evaluating models that accommodate trend, seasonal, and cyclical structures. To evaluate the Gegenbauer process, the time series is detrended and deseasonalised using {\tt fit\_season <- tslm(y $\sim$ trend + season); y\_detrend <- residuals(fit\_season)} (see Appendix).

The second dataset \citep{clette2014revisiting} records the monthly mean relative sunspot numbers from 1749 onward, originally compiled by 
the Solar Influences Data Analysis Center (SIDC). The series is well known for its approximately 11-year solar cycle and is widely used to study nonlinear dynamics, long memory, and cyclical behaviour. Transformation {\tt log(y+1)} is applied to stabilise the variance.

The third dataset, the Southern Oscillation Index (SOI),  measures the standardised difference in sea-level pressure between Tahiti and Darwin, as a key indicator of the El Ni\title{n}o–Southern Oscillation (ENSO) phenomenon. Monthly SOI data reflect large-scale ocean–atmosphere interactions and typically exhibit irregular cycles of about 2–7 years, making the series suitable for studying cyclical dependence and climate variability.

\begin{figure}[htbp]
\centering
\includegraphics[width=4.3cm,height=4.7cm]{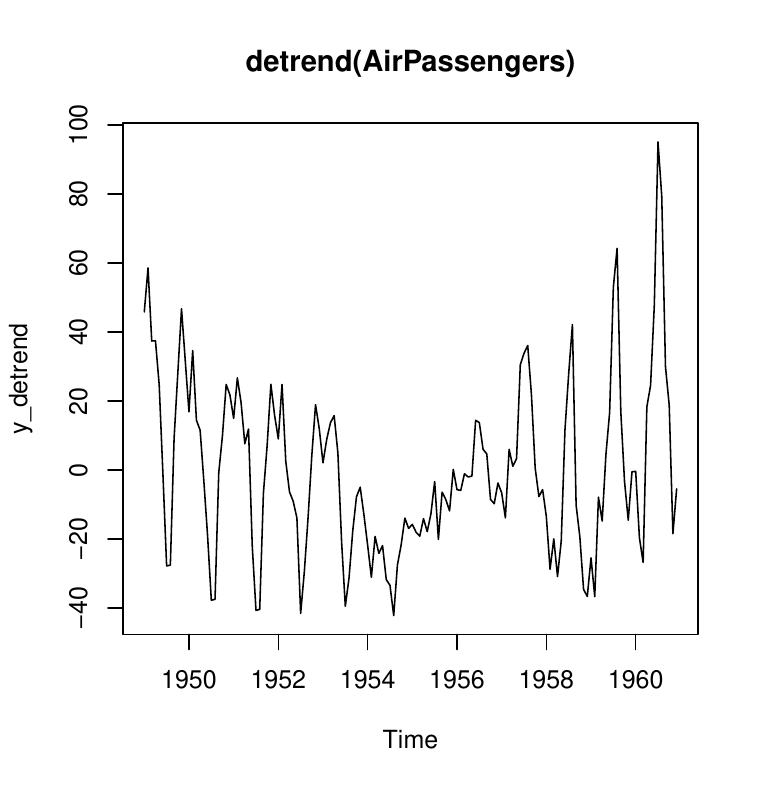}
\includegraphics[width=4.3cm,height=4.7cm]{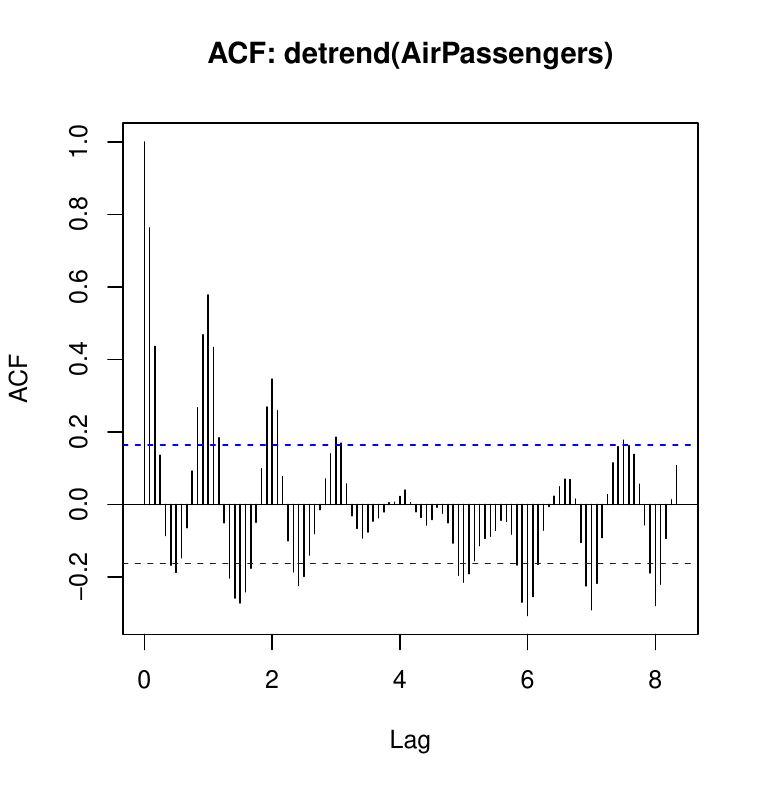} 
\includegraphics[width=4.3cm,height=4.7cm]{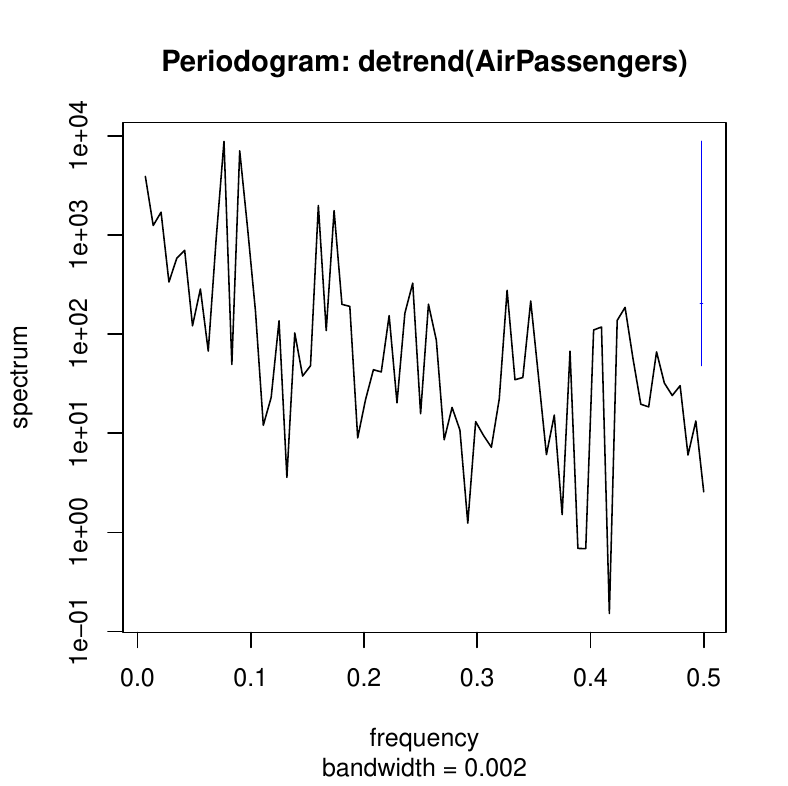} 
\includegraphics[scale=0.35]{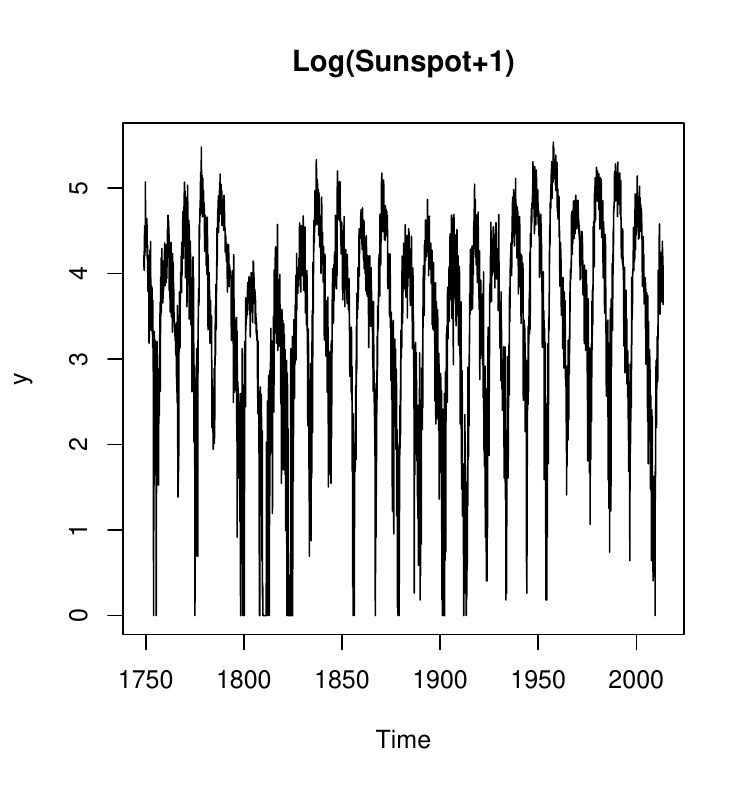} \hspace{-2mm}
\includegraphics[scale=0.35]{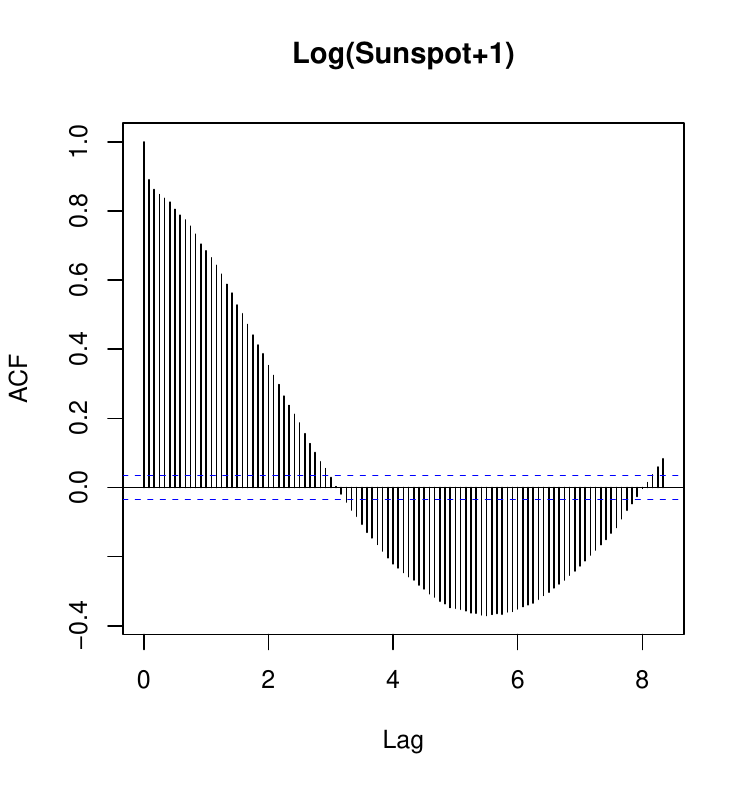} \hspace{-2mm}
\includegraphics[width=4.3cm,height=4.7cm]{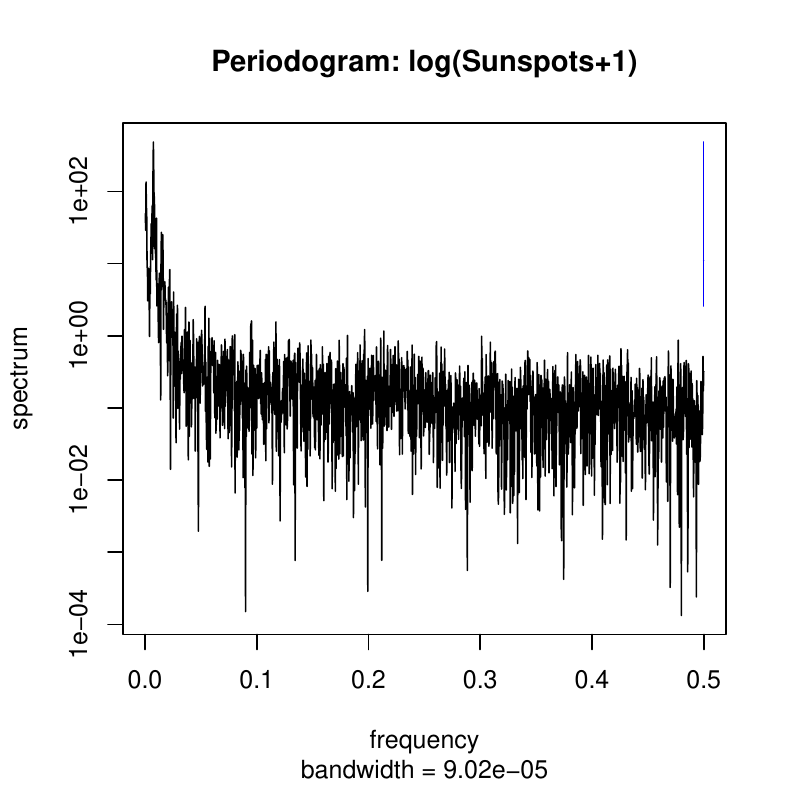} 
\includegraphics[scale=0.35]{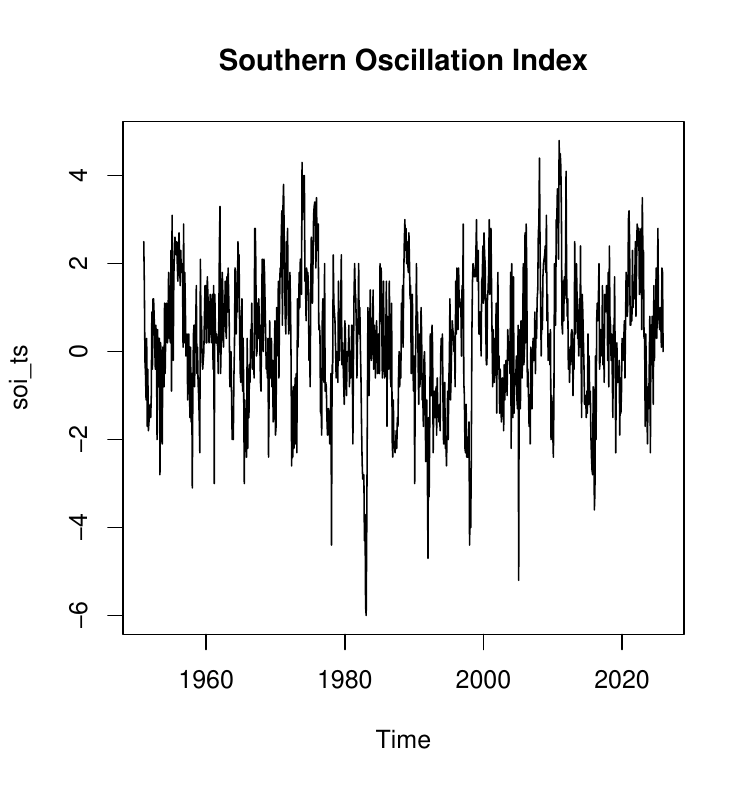} \hspace{-2mm}
\includegraphics[scale=0.35]{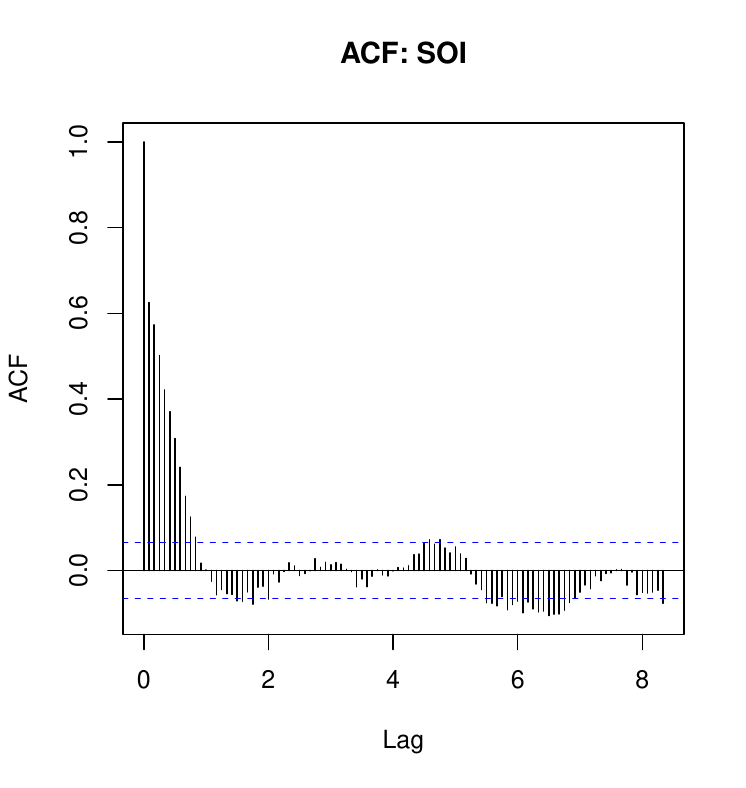} \hspace{-2mm}
\includegraphics[width=4.3cm,height=4.7cm]{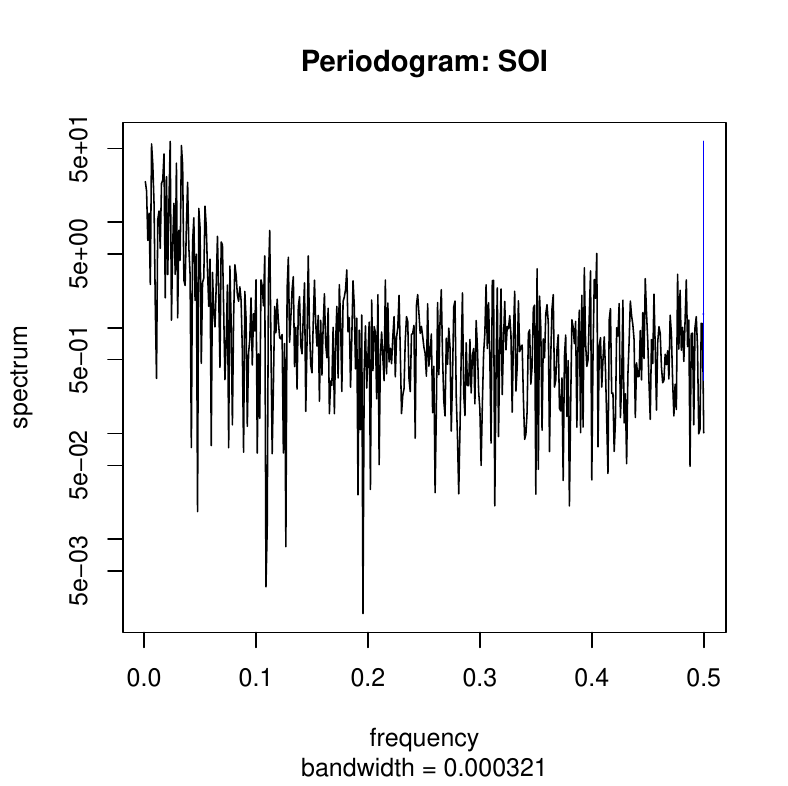}
\includegraphics[width=4.3cm,height=4.7cm]{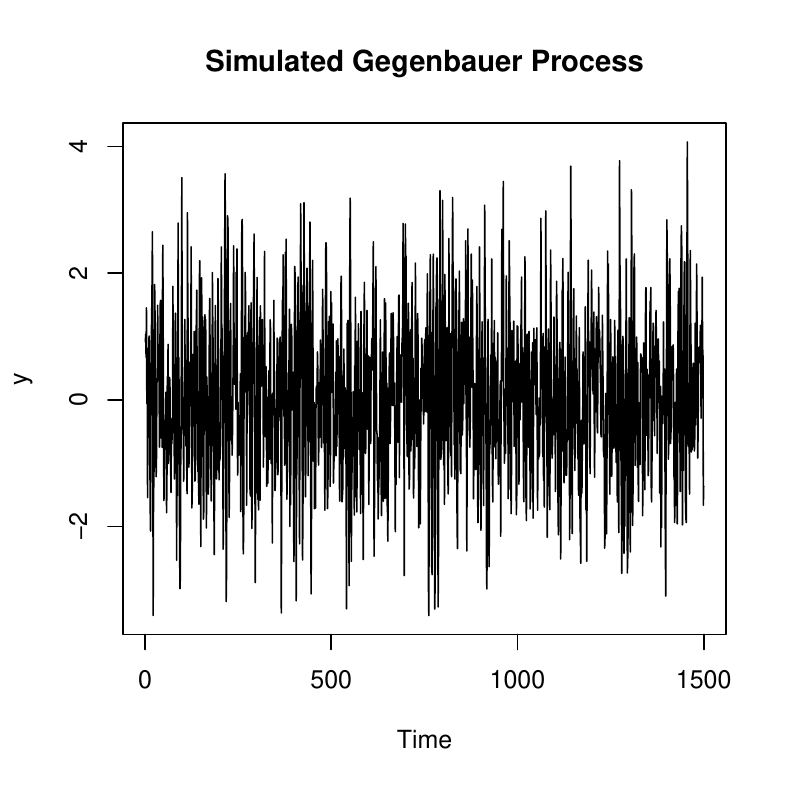}
\includegraphics[width=4.3cm,height=4.7cm]{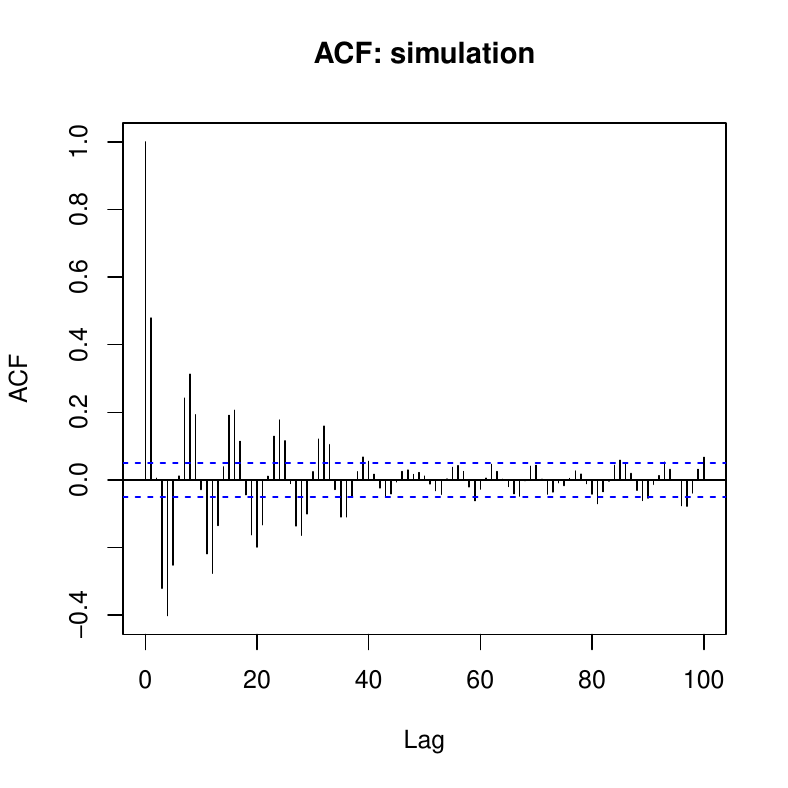}
\includegraphics[width=4.3cm,height=4.7cm]{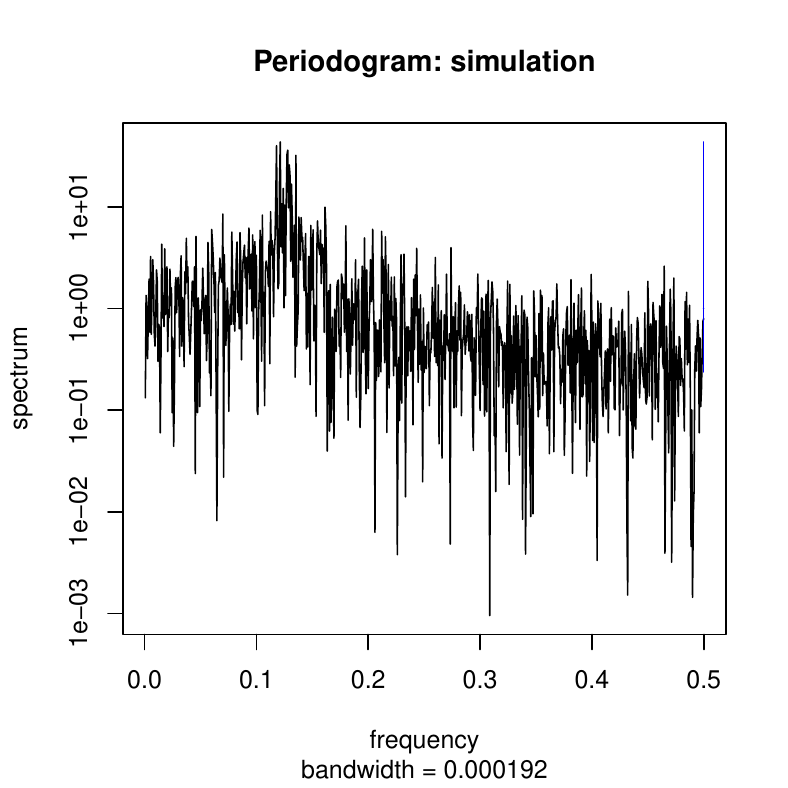}
\caption{Row 1: Detrended and deseasonalised Air Passengers data; Row 2: log(sunspot +1); Row 3: Southern Oscillation Index data; Row 4: data simulated from standard GARMA model. Column 1: transformed data; Column 2: ACF; Column 3: periodogram. The periodogram refers to residuals after removing the deterministic seasonality for the Air Passengers data.}
\label{fig:all}
\end{figure}

All results are reported in Table~\ref{tab:garma_full}. For the Air Passengers data, $\mu \approx 0$, $u=0.8870$ and $d=0.5000$ (both highly significant). The 
reported frequency $f= \arccos(u)/(2\pi)=0.0764$ in cycles per unit time and the period is $\mathcal{T}=1/f=13.1$ months. 
As $d=0.5$, it is till mean-reverting, but at the edge of stationarity meaning that variance becomes infinite (or diverging) in theory. This is often called a nonstationary but not an explosive process. The ACF in Figure~\ref{fig:all} (mid row 1) decays very slowly and periodically, indicating strong cyclical or seasonal persistence.
The periodogram (row 1 right; x-axis labels frequency in cycles per unit time, year) shows that the detrended and seasonality adjusted data peaks at $\omega_0 \approx$ 0.08
which implies $u_0=\cos(2\pi \, 0.08) \approx 0.8763$ and is close to the estimate $u=0.8870$. 

For the sunspots series, it displays a strong persistence ($d=0.363$) and a cycle of about 132 months ($\approx$ 11 years; $u=0.9989 \approx 1$), consistent with the well-known solar cycle, confirming pronounced cyclical long memory. The ACF in Figure~\ref{fig:all} (mid row 2) also confirms the longer period.  In contrast, SOI exhibits a shorter cycle ($\approx$  56 months; $u=0.9938$) and a smaller $d=0.242$, suggesting weaker but still significant cyclical dependence consistent with ENSO-type climate variability. Again, The ACF in Figure~\ref{fig:all} (mid row 3) shows shorter and less clear periods. The simulated time series follows GARMA model  with $n=1500$, $u=0.7$, and $d=0.35$. The simulation codes are provided in Appendix A2. Parameter estimates show close agreement with the true values and ACF in mid row 4 of Figure~\ref{fig:all} shows the clear and short periods.  Overall results demonstrate that the GARMA model effectively captures different strengths and time scales of cyclical long memory across economic, solar, and climate time series.


\begin{table}[htbp]
\centering
\caption{Parameter estimates of one-factor GARMA(0,0) model. The true values for the simulated data are $\mu=0$, $u=0.7$,  $d=0.35$ and $\sigma^2=1$.}
\label{tab:garma_full}
\begin{tabular}{lcccc}
\toprule
 & AirPassengers & Sunspots & SOI & Simulation\\
\midrule
Sample size $n$ & 144 & 3177 & 900 & 1500 \\
Mean ($\mu$)          & 0.0000 & 3.4776 & 0.2531 & 0.0326\\
s.e. ($\mu$)           & (2.100) & (0.0211) & (0.0515) & (0.0324) \\
$u$                    & 0.8870  & 0.9989  & 0.9938 & 0.6937 \\
s.e. ($u$)              & (0.0080) & (0.00005) & (0.0006) & (0.0016) \\
Exponent $d$         & 0.5000  & 0.3626  & 0.2422 & 0.3606 \\
s.e. ($d$)              & (0.0329) & (0.0051) & (0.0100) & (0.0111) \\
Frequency $f$        & 0.0764  & 0.0076  & 0.0178 & 0.1280 \\
Period ($1/f$)         & 13.090  & 132.38  & 56.25 & 7.813 \\
$\sigma^2$             & 38.754  & 0.0403  & 0.2120 & 0.1557 \\
\bottomrule
\end{tabular}
\end{table}

\begin{table}[htbp]
\centering
\caption{Parameter estimates of two-factor GARMA(0,0) model. The true values for the simulated data are $\mu=0$, $\mathbf{u}=(0.7,0.2)$, $\mathbf{d}=(0.3,0.4)$ and $\sigma^2=1$. The last column under Simulation is when fitting the data simulated from two-factor GARMA(0,0) to standard GARMA(0,0).}
\label{tab:garma2}
\begin{tabular}{lccccc}
\toprule
 & \multicolumn{2}{c}{AirPassengers } & \multicolumn{3}{c}{Simulation} \\ \midrule
Sample size $n$ & \multicolumn{2}{c}{144} & \multicolumn{2}{c}{2000} & 2000 \\
Mean ($\mu$)          & \multicolumn{2}{c}{0.0000} & \multicolumn{2}{c}{0.0186} & 0.0186 \\
s.e. ($\mu$)           & \multicolumn{2}{c}{(2.100)} &  \multicolumn{2}{c}{(0.0347)} & (0.0347) \\
$u$                    & 0.8395  & 0.9991  & 0.6956 & 0.1905 & 0.2608 \\
s.e. ($u$)              & (0.0103) & (0.0134) & (0.0009) & (0.0013) & (0.0012) \\
Exponent $d$         & 0.4885  & 0.1110  & 0.4892 & 0.4630 & 0.5000 \\
s.e. ($d$)              & (0.0773) & (0.0099) & (0.0127) & (0.0111) & (0.0122) \\
Frequency $f$        & 0.0914  & 0.0069  & 0.1276 & 0.2195 & 0.2080 \\
Period ($1/f$)         & 10.9374  & 144.00  & 7.8383 & 4.5558 & 4.8077 \\
$\sigma^2$             & \multicolumn{2}{c}{34.860}  & \multicolumn{2}{c}{0.1762} & 0.2280 \\
\bottomrule
\end{tabular}
\end{table}

\subsubsection{Two-factor GARMA model}
We demonstrate the two-factor GARMA model using Air Passengers and simulated data when true values $\mu=0$, $\mathbf{u}=(0.7,0.2)$, $\mathbf{d}=(0.3,0.4)$ and $\sigma^2=1$ with $n=2000$. The codes for the simulation are provided in Appendix A3. Figure~\ref{fig:sim2} plots the simulated time series together with ACF and Periodogram. Parameter estimates and standard errors are reported in Table~\ref{tab:garma2}. Results show that $u_k$ are estimated to high level of accuracy; however, $d_k$ estimates are less accurate and only one of the frequency peaks is close to the estimated frequency  ($f=0.2195$) in Table~\ref{tab:garma2}. The last column in the table reports the parameter estimates when fitted to a standard GARMA model. Results show that $u$ is between $u_1$ and $u_2$ and $d$ becomes higher. The ACF in Figure~\ref{fig:sim2} show some distorted periodic trend and the periodogram displays two peaks at $\omega_0=(0.13,0.22)$ which indicates $u_0=\big(\cos(2\pi \, 0.13), \,\cos(2\pi \, 0.22)\big)=(0.685, \, 0.187)$ and they are again close enough to $(u_1, \, u_2)$. \par \vspace{3mm}

When Air Passengers data is fitted to the two-factor GARMA model, the first factor parameters $u_1, d_1, f_1$ are close to those of one-factor GARMA model but $u_2$ is close to 1 indicating no long memory, $d_2=0.1110$ displays much lower persistence and period=144 is much longer.  

\begin{figure}[htbp]
\centering
\includegraphics[width=4.3cm,height=4.7cm]{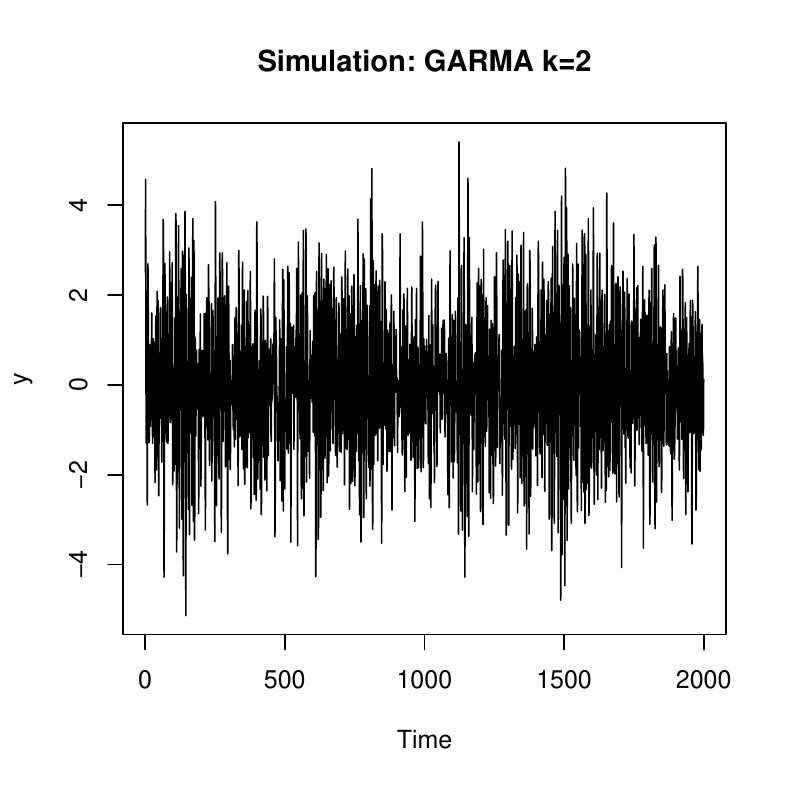}
\includegraphics[width=4.3cm,height=4.7cm]{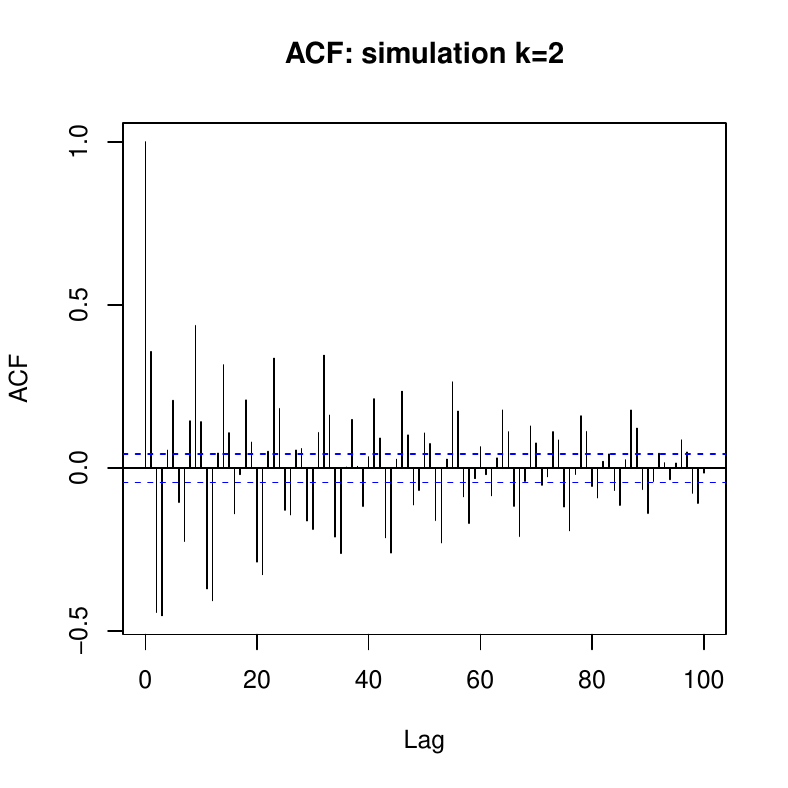} 
\includegraphics[width=4.3cm,height=4.7cm]{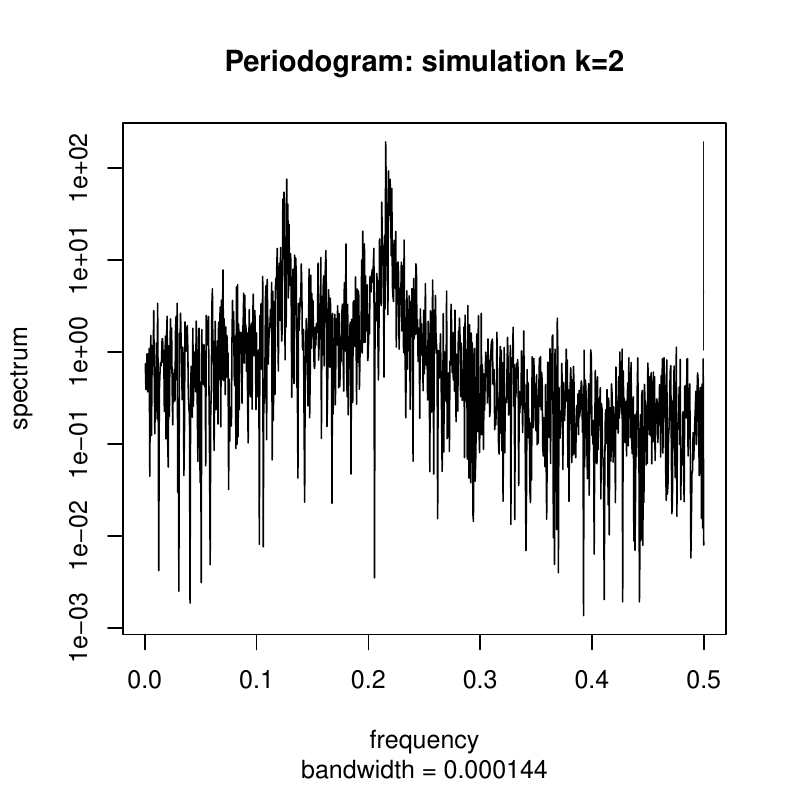} 
\caption{Plot 1: simulated data from two-factor GARMA model; Plot 2: ACF; Plot 3: periodogram.}
\label{fig:sim2}
\end{figure}





\subsection{GSV models using the Bayesian RStan package} \label{sec:GSVapp}

We present an empirical illustration of GSV model using simulation and compared GSV with HAR and ARFIMA-SV benchmarks using a realized-volatility proxy for the S\&P 500 index. See \cite{dissanayake2018fractionally} for details.  The RStan codes for data simulation are provided in Appendix B1 and estimation in Appendix B2.

\subsubsection{Standard GSV}
\begin{figure}[htbp]
\centering
\includegraphics[width=4.3cm,height=4.7cm,,page=4]{Figures/GSV.pdf}
\includegraphics[width=4.3cm,height=4.7cm,,page=5]{Figures/GSV.pdf}
\includegraphics[width=4.3cm,height=4.7cm,,page=6]{Figures/GSV.pdf} 
\includegraphics[width=4.3cm,height=4.7cm,,page=7]{Figures/GSV.pdf}
\includegraphics[width=4.3cm,height=4.7cm,,page=8]{Figures/GSV.pdf}
\includegraphics[width=4.3cm,height=4.7cm,,page=9]{Figures/GSV.pdf}
\includegraphics[width=4.3cm,height=4.7cm,page=1]{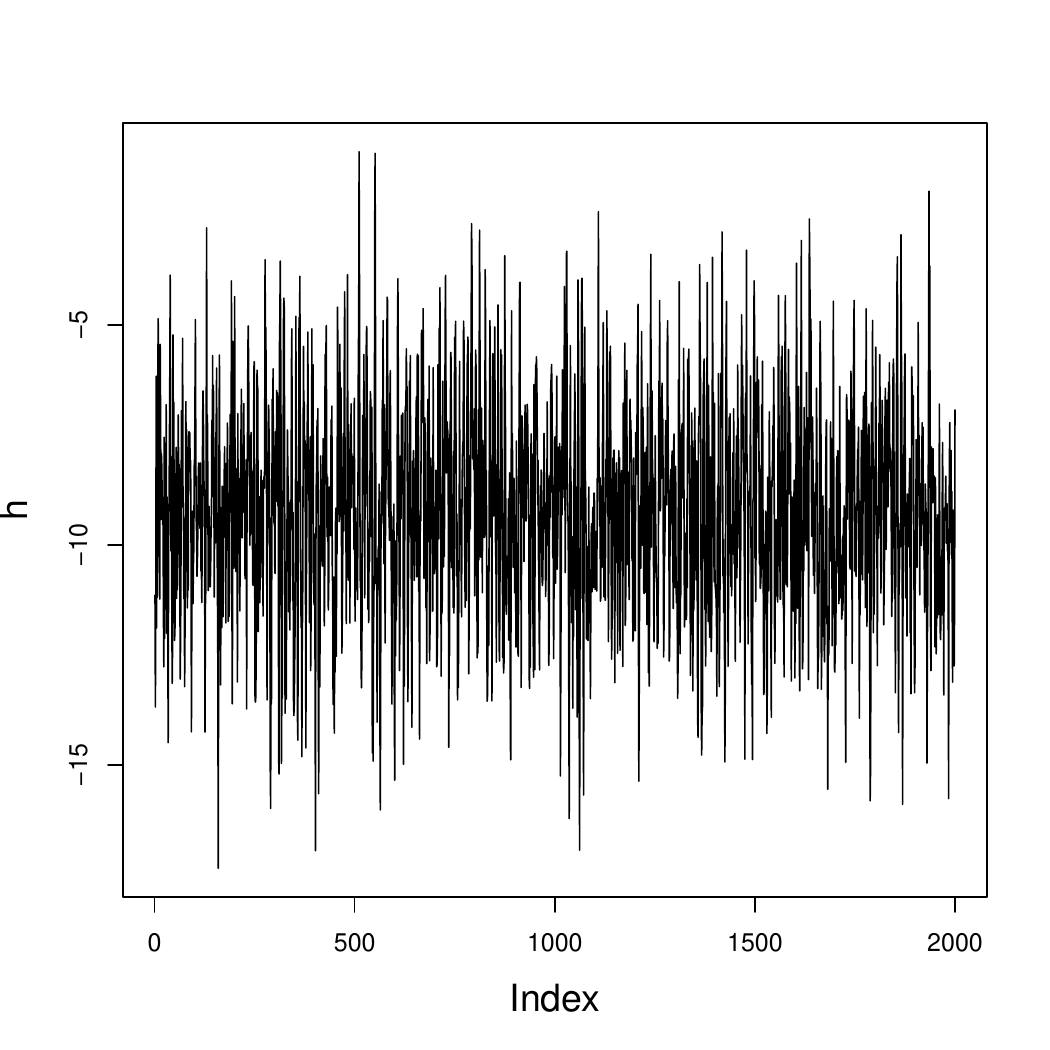}
\includegraphics[width=4.3cm,height=4.7cm,page=2]{Figures/GSV.pdf} 
\includegraphics[width=4.3cm,height=4.7cm,page=3]{Figures/GSV.pdf} 
\caption{Plots of One-Factor GSV model. Row 1: Simulated observed process $\{y_t\}$; Row 2: $\{\log y^2_t\}$; Row 3: Simulated latten process $\{h_t\}$. Column 1: data; Column 2: ACF; Column 3: periodogram.}
\label{fig:GSV1}
\end{figure}

We first simulate a time series ${y_t}$ from GSV model in Eq.~\eqref{eq:gsvMean} and \eqref{eq:gsvVar}  with parameters set to $k = 1$, $u = 0.8$, $d = 0.3$, and $\sigma_\eta = 2$.  In this simulation study, the sum of terms  
in Eq.~\eqref{eq:GegenCoeff} 
is truncated at $J = 50$. 
While the ACF plot of the observed series ${y_t}$ in Figures \ref{fig:GSV1} (row 1) shows minimal autocorrelation, the ACF plot of $\log y_t^2$ in row 2 displays a similar dependence structure to that of the ACF in row 3 of latent process, ${h_t}$ which exhibits clear Gegenbauer long-memory behaviour. This pattern confirms the characteristic of GSV model. Table \ref{tab:GSV2} (left panel) summarises the true parameter values,  the posterior means obtained from the fitted model and the posterior standard errors. The results indicate that the Bayesian estimation approach achieves a high level of accuracy.

\ignore{  
\begin{table}[!h]
    \centering
        \begin{tabular}{llll}
\toprule
 & $u$ & $d$ & $\sigma_\eta$ \\
\midrule
True parameter & 0.8 & 0.3 & 2 \\
Posterior mean & 0.7945 & 0.3249 & 1.8972 \\
Posterior standard error & 0.0092 & 0.0203 & 0.0637 \\
\bottomrule
\end{tabular}
    \caption{True parameter values, the posterior mean estimates and posterior standard errors of data simulated from and fitted to One-Factor Gegenbauer SV model using Bayesian approach via RStan}
   \label{tab:GSV}
\end{table}
}  

\subsubsection{Two-Factor GSV}
\begin{figure}[htbp]
\centering
\includegraphics[width=4.3cm,height=4.7cm,,page=4]{Figures/GSV2.pdf}
\includegraphics[width=4.3cm,height=4.7cm,,page=5]{Figures/GSV2.pdf}
\includegraphics[width=4.3cm,height=4.7cm,,page=6]{Figures/GSV2.pdf} 
\includegraphics[width=4.3cm,height=4.7cm,,page=7]{Figures/GSV2.pdf}
\includegraphics[width=4.3cm,height=4.7cm,,page=8]{Figures/GSV2.pdf}
\includegraphics[width=4.3cm,height=4.7cm,,page=9]{Figures/GSV2.pdf}
\includegraphics[width=4.3cm,height=4.7cm,page=1]{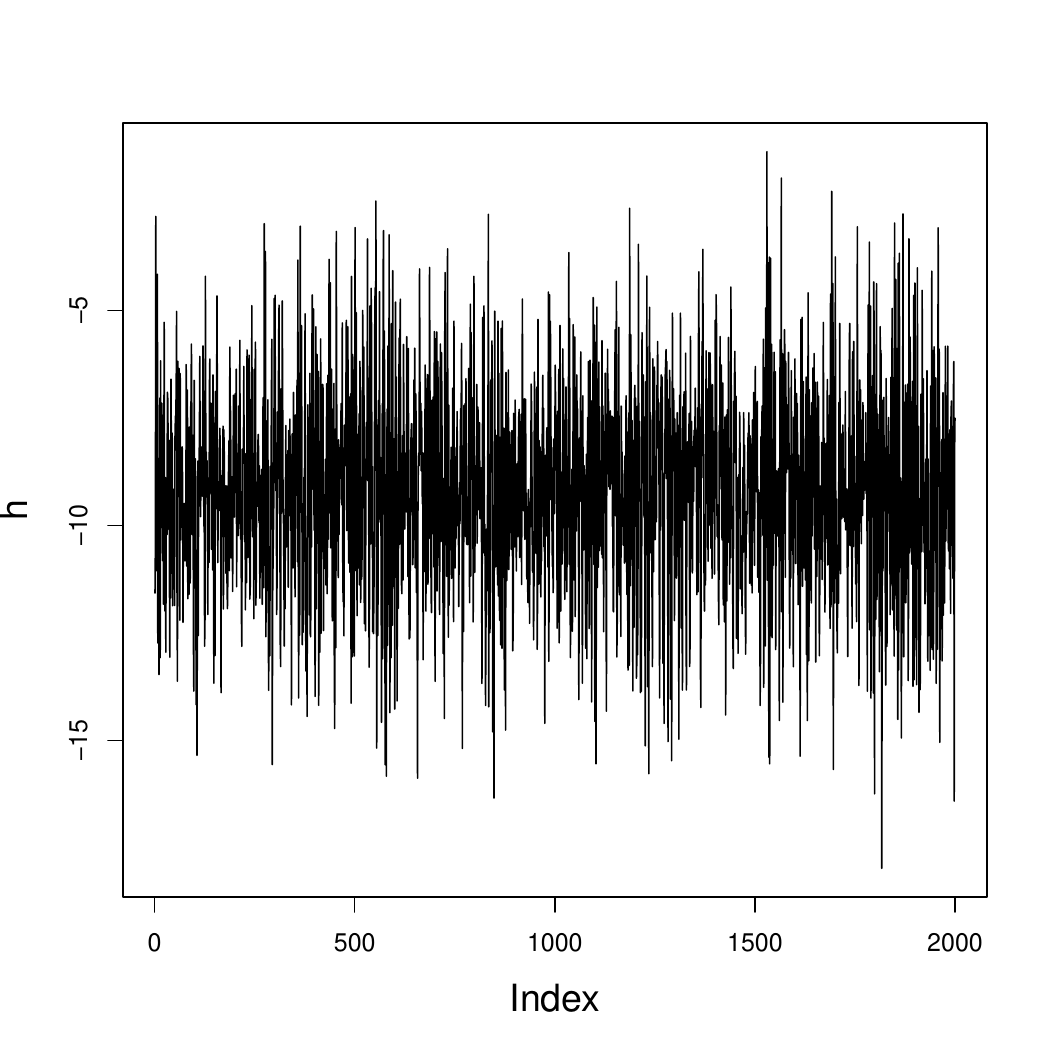}
\includegraphics[width=4.3cm,height=4.7cm,page=2]{Figures/GSV2.pdf} 
\includegraphics[width=4.3cm,height=4.7cm,page=3]{Figures/GSV2.pdf} 

\caption{Plots of Two-Factor GSV model. Row 1: Simulated observed process $\{y_t\}$; Row 2: $\{\log y^2_t\}$; Row 3: Simulated latten process $\{h_t\}$. Column 1: data; Column 2: ACF; Column 3: periodogram.}
\label{fig:GSV2}
\end{figure}

Our second study simulates a time series $\{y_t\}$ from the $k$-factor GSV model specified in Eq.~\eqref{eq:gsvMean} and \eqref{eq:KGSV_latent}, with parameters set to $k = 2, \mathbf{u} = (0.8, -0.5), \mathbf{d} = (0.3, 0.4)$, and $\sigma_\eta = 2$. In this simulation, the summation in Eq.~\eqref{eq:GegenCoeff} is again truncated at $J = 50$. 
The ACF plot of $h_t$, shown in Figure \ref{fig:GSV2} (row 3), exhibits multiple frequencies. Similar to the one-factor GSV case, the ACF plot of $\log y_t^2$ in row 2 demonstrates a dependence structure comparable to that of the latent process $\{h_t\}$. This pattern is consistent with the characteristic properties of the GSV model. Table \ref{tab:GSV2} (right panel) presents a comparison between the true parameter values, the posterior means obtained from the fitted model, and the corresponding posterior standard errors. The results indicate that the Bayesian estimation approach continues to achieve a high level of accuracy for the two-factor GSV model.

\begin{table}[]
    \centering
    \begin{tabular}{llllllllll}
\toprule
& \multicolumn{3}{l}{Standard GSV} & &\multicolumn{5}{l}{2-factor GSV} \\ \cline{2-4} \cline{6-10}
& $u$ & $d$ & $\sigma_\eta$ & & $u_1$ & $u_2$ & $d_1$ & $d_2$ & $\sigma_\eta$ \\
\midrule
True parameter& 0.8 & 0.3 & 2 & & -0.5 & 0.8  & 0.3 & 0.4 & 2.0 \\
Posterior mean & 0.7945 & 0.3249 & 1.8972  & & -0.4970 & 0.8032  & 0.2821 & 0.4352 & 1.9167 \\
Posterior standard error & 0.0092 & 0.0203 & 0.0637 & & 0.0118 & 0.0087 & 0.0245 & 0.0238 & 0.0625 \\
\bottomrule
\end{tabular}
\caption{True parameter values, the posterior mean estimates and posterior standard errors of data simulated from and fitted to Standard (left panel) and Two-Factor (right panel) Gegenbauer SV model using Bayesian approach via RStan}
   \label{tab:GSV2}
\end{table}

\ignore{ 
\begin{table}[]
    \centering
    \begin{tabular}{llllll}
\toprule
 & $u_1$ & $u_2$ & $d_1$ & $d_2$ & $\sigma_\eta$ \\
\midrule
True parameter & -0.5 & 0.8  & 0.3 & 0.4 & 2.0 \\
Posterior mean & -0.4970 & 0.8032  & 0.2821 & 0.4352 & 1.9167 \\
Posterior standard error & 0.0118 & 0.0087 & 0.0245 & 0.0238 & 0.0625 \\
\bottomrule
\end{tabular}
\caption{True parameter values, the posterior mean estimates and posterior standard errors of data simulated from and fitted to Two-Factor Gegenbauer SV model using Bayesian approach via RStan}
   \label{tab:GSV2}
\end{table}
} 

\subsubsection{Comparison with benchmark models: HAR and ARFIMA-SV}

This empirical illustration uses a realized-volatility proxy for the S\&P 500 index, comparing GSV model with HAR and ARFIMA-SV benchmarks. The dataset spanning the period from 1 January 2000 to 31 December 2025 was obtained from Yahoo Finance,  containing 6,538 observations. Among these observations, four instances of zero returns 
are considered highly unusual reflecting potential  recording 
errors and so are excluded from the analysis. 

Daily log returns $y_t$ were computed as the logarithmic difference between the closing price on a given trading day and the previous day. 
The realized volatility proxy is constructed as
$
RV_t = y_t^2,
$
and the logarithmic transformation $z_t = \log RV_t$ is applied for modelling. The time-series plots, ACFs, and periodograms  in Figure~\ref{fig:GSV1} for $y_t$, $y_t^2$ and $z_t$ (row 1-3) indicate strong persistence, as evidenced by the slowly decaying ACFs. The periodograms exhibit pronounced power at low frequencies but no dominant peaks at non-zero frequencies, suggesting that the long memory dependency centred at frequency zero displaying weak cyclical or seasonal long-memory behaviour.
This suggests that the persistence in the series is primarily driven by standard fractional integration rather than periodic long-memory behaviour. 

The two benchmark models for $z_t$ are given by respectively
\begin{eqnarray*}
\mbox{HAR:} \qquad z_t & = & \beta_0 + \beta_1 z_{t-1} + \beta_2 \bar{z}^{(w)}_{t-1} + \beta_3 \bar{z}^{(m)}_{t-1} + \epsilon_t, \\
\mbox{ARFIMA-SV:} \qquad z_t &= &  \mu + h_t + \xi_t, \qquad
(1-B)^d h_t = \eta_t,
\end{eqnarray*}
where $\bar{z}^{(w)}_{t-1}$ and $\bar{z}^{(m)}_{t-1}$ denote weekly and monthly moving averages, respectively and
$d\in(0,0.5)$ captures long memory at zero frequency. They are compared with one and two-factor GSV models in Table~\ref{tab:sp500_reg2} and \ref{tab:S&P SVmodel} using the mean squared error (MSE). As shown in Eq.~\eqref{eq:xi mean and var}, 
the observed series satisfies
$
\mathbb{E}(z_t) \approx E(h_t) - 1.27.
$
Accordingly, the MSE is defined as
$
MSE = \frac{1}{N}\sum_{t=1}^{N} [z_t-(\hat{h}_t - 1.27)]^2,
$
where $\hat{h}_t$ denotes the posterior mean estimate of the latent volatility process $h_t$.

\begin{figure}[htbp]
\centering
\includegraphics[width=4.3cm,height=4.7cm,page=1]{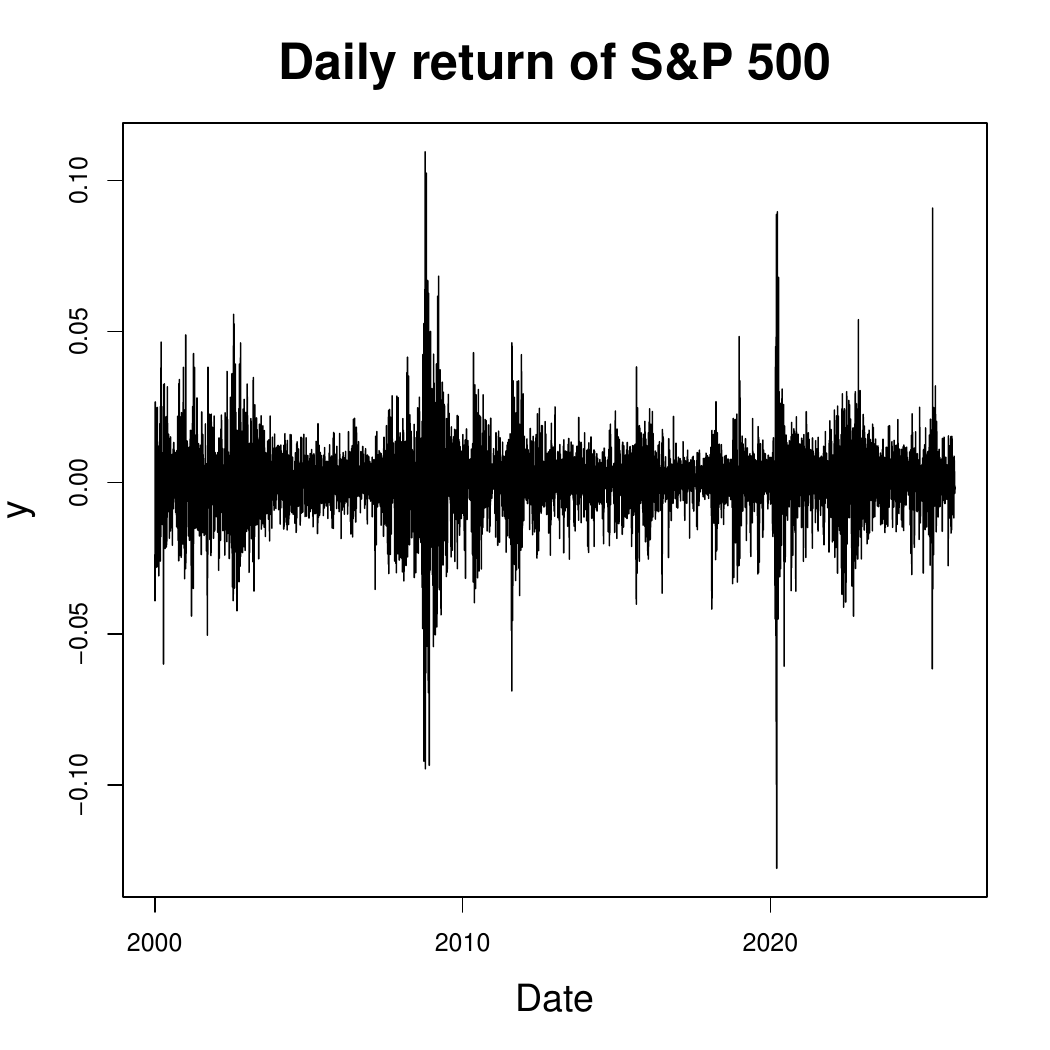}
\includegraphics[width=4.3cm,height=4.7cm,page=2]{Figures/sp500.pdf} 
\includegraphics[width=4.3cm,height=4.7cm,page=3]{Figures/sp500.pdf}
\includegraphics[width=4.3cm,height=4.7cm,page=4]{Figures/sp500.pdf}
\includegraphics[width=4.3cm,height=4.7cm,page=5]{Figures/sp500.pdf}
\includegraphics[width=4.3cm,height=4.7cm,page=6]{Figures/sp500.pdf} 
\includegraphics[width=4.3cm,height=4.7cm,page=7]{Figures/sp500.pdf}
\includegraphics[width=4.3cm,height=4.7cm,page=8]{Figures/sp500.pdf}
\includegraphics[width=4.3cm,height=4.7cm,page=9]{Figures/sp500.pdf}
\caption{Plots of S\&P 500 data. Row 1: Log-return process $\{y_t\}$; Row 2: Square of Log-return process $\{y_t^2\}$; Row 3: Log of squared Log-return process $\{\log y^2_t\}$. Column 1: data; Column 2: ACF; Column 3: periodogram.}
\label{fig:GSV3}
\end{figure}

\ignore{ 
\begin{table}[htbp]
\centering
\caption{Parameter estimates from a regression model on S\&P 500 data. 
}
\label{tab:sp500_reg}
\begin{tabular}{lcccc}
\toprule
 & Estimate & Std. Error & t value & Pr($>|t|$) \\
\midrule
(Intercept) & -0.23871 & (0.09743) & -2.450 & 0.0143 \\
$y_{lag1}$  & -0.30034 & (0.01157) & -25.949 & $<0.01$ \\
$y_{w}$     & 1.38463  & (0.02441) & 56.733  & $<0.01$ \\
$y_{m}$     & -0.11936 & (0.02505) & -4.765  & $<0.01$ \\
\bottomrule
\end{tabular}
\end{table}
} 

\begin{table}[htbp]
\centering
\caption{Parameter estimates and standard error for HAR model fitted to S\&P 500 data. }
\label{tab:sp500_reg2}
\begin{tabular}{lccccc}
\toprule
& Intercept $(\beta_0)$ & $\beta_1$ & $\beta_2$ & $\beta_3$ & \bf MSE\\ \toprule
Estimate & -2.82483 & -0.05242 & 0.22630 & 0.56576 & \bf 5.9013 \\
Standard Error & 0.29758 & 0.01430 & 0.03425 & 0.04059 & \\
\bottomrule
\end{tabular}
\end{table}

 For the HAR model (codes in Appendix C), the unconditional long-term mean is approximately equal to the sample mean of ${y_t}$ and is given by
$
\mathbb{E}(z_t) = 
-2.82483/(1 + 0.05242 - 0.22630 - 0.56576) = 10.84971.
$
The corresponding mean of the latent volatility process $\{h_t\}$ is
$
\mathbb{E}(h_t) = -10.84971 + 1.27 = -9.57971,
$
which is highly consistent with the posterior estimates of $\mu$ from both the GSV and ARFIMA-SV models, providing additional evidence for the adequacy and internal consistency of these models.   In addition, the best MSE in Table~\ref{tab:S&P SVmodel} for ARFIMA-SV model agrees with the spectral analysis suggesting that the ARFIMA-SV model is sufficient to capture the underlying dependence structure in the data.

\begin{figure}
    \centering
    \includegraphics[width=0.9\linewidth,height=0.25\textheight]{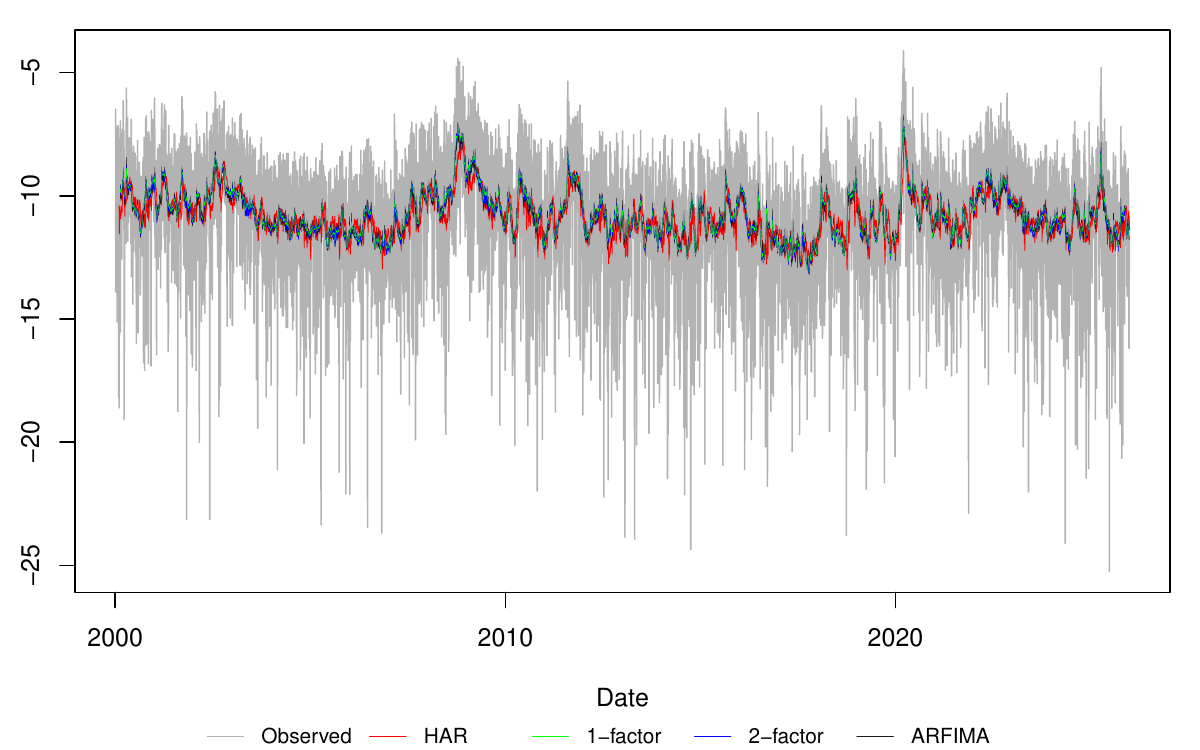}
    \caption{Observed and fitted values of $z_t=\log y^2_t$ using HAR, standard GSV, two-factor GSV and ARFIMA-SV models applied to S\&P 500 data. }
    \label{fig:fitted}
\end{figure}

Furthermore, the posterior mean of $u$ and $u_2$ in the standard and two-factor GSV models, respectively, are both close to $1$. This finding suggests that the GSV models effectively reduce to the standard long-memory SV framework. 
Overall, the empirical results indicate that ARFIMA-SV model is sufficient for accurately capturing the persistence structure in the volatility process of S\&P 500, while 
GSV model provides limited additional improvement. Fitted values of $\mathbb{E}(z_t)$ across models are plotted in Figure \ref{fig:fitted}.

\begin{table}[]
    \centering
    \caption{The posterior mean estimates and posterior standard errors for ARFIMA-SV, one-factor GSV and two-factor GSV models fitted to S\&P 500 using Bayesian approach via RStan}
    \label{tab:S&P SVmodel}    
    \begin{tabular}{llllllll} \toprule
 & $u$ or $u_1$ & $u_2$ & $d$ or $d_1$ & $d_2$ & $\mu$ & $\sigma_\eta$  & \bf MSE\\
\midrule \midrule
\multicolumn{7}{l} {\bf ARFIMA SV model} & \bf 4.7495 \\ 
Posterior mean & - & - &  0.4948 & & -9.5450 & 0.6603 & \\
Posterior standard error & - & - & 0.0037 & & 0.0532 & 0.0221 & \\
\bottomrule \bottomrule
\multicolumn{7}{l} {\bf One-factor GSV model} & \bf 5.2392 \\ 
Posterior mean & 0.9989 & - & 0.4232 & - & -9.4712 & 0.3099 & \\
Posterior standard error & 0.0004 & - & 0.0240 & - & 0.0659 & 0.0362 & \\ 
\bottomrule 
\multicolumn{7}{l} {\bf Two-factor GSV model} & \bf 5.0664 \\ 
Posterior mean & -0.7060 & 0.9988 & 0.3780 & 0.4502 & -9.4964 & 0.4203 & \\
Posterior standard error & 0.0305 & 0.0004 & 0.0245 & 0.0238 & 0.0664 & 0.0375 & \\
\bottomrule
\end{tabular}
\end{table}

\ignore{   
\begin{table}[]
    \centering
    \begin{tabular}{lllll}
\toprule
 & $u$ & $d$ & $\mu$ & $\sigma_\eta$ \\
\midrule
Posterior mean & 0.9989 & 0.4232 & -9.4712 & 0.3099 \\
Posterior standard error & 0.0004 & 0.0240 & 0.0659 & 0.0362 \\ 
\bottomrule
&&&& \hspace{-1cm}MSE: 5.2392
\end{tabular}
    \caption{The posterior mean estimates and posterior standard errors of S\&P 500 fitted to One-Factor Gegenbauer SV model using Bayesian approach via RStan}
    \label{tab:placeholder}
\end{table}

\begin{table}[]
    \centering
    \begin{tabular}{lllllll} \toprule
 & $u_1$ & $u_2$ & $d_1$ & $d_2$ & $\mu$ & $\sigma_\eta$ \\
\midrule
Posterior mean & -0.7060 & 0.9988 & 0.3780 & 0.4502 & -9.4964 & 0.4203 \\
Posterior standard error & 0.0305 & 0.0004 & 0.0245 & 0.0238 & 0.0664 & 0.0375 \\

\bottomrule
&&&&&& \hspace{-1cm}MSE: 5.0664
\end{tabular}
    \caption{The posterior mean estimates and posterior standard errors of S\&P 500 fitted to Two-Factor Gegenbauer SV model using Bayesian approach via RStan}
    \label{tab:placeholder}
\end{table}
}  

\section{Conclusion and Future Directions} \label{ch:8}

GSV models provide a flexible framework for capturing both long-range dependence and cyclical persistence in financial volatility. Their natural integration with realized volatility and multivariate systems makes them highly relevant for modern financial econometrics. The empirical illustration based on a realized-volatility proxy for the S\&P 500 index indicates that multi-factor GSV models can offer forecasting gains relative to standard HAR and ARFIMA-SV benchmarks, particularly when multiple persistent cycles are present. Leverage effects can be incorporated naturally through correlation between return and volatility innovations, further improving the realism and applicability of GSV models in asset pricing and risk management.



Key open challenges for GSV models include 
disentangling long-memory and rough volatility effects in finite samples;
developing robust tests for structural breaks in long-memory volatility;
scalable estimation in high-dimensional multivariate settings;
applications to energy, climate and carbon markets where seasonal long memory is prominent; and 
integrating GSV with option-implied volatility and term-structure models.
These topics provide a rich agenda for further research at the interface of time series analysis, financial econometrics, and SV modelling. More recently, developments in machine learning techniques and artificial intelligence have generated renewed interest integrating the field with LMSV and GSV. They are promising area to explore within the machine learning framework.



\selectlanguage{english}
\bibliography{Bib.bib}
\end{document}